\documentclass[prd,aps,preprint,tightenlines,superscriptaddress,nofootinbib,showpacs,showkeys,floatfix]{revtex4}
\usepackage{amsfonts}
\usepackage{array}
\usepackage{epsfig}
\usepackage{rotating}
\usepackage{multirow}

\usepackage{amsmath}    
\usepackage{verbatim}   
\usepackage{color}      
\usepackage{colordvi}

\usepackage{graphicx}

\usepackage{hyperref}
\hypersetup{pdftitle={},pdfcreator={},linkcolor=[rgb]{0.15,0.35,0.75},colorlinks=true,citecolor=[rgb]{0.675,0,0.2},urlcolor=[rgb]{0.15,0.35,0.65}}

\newcommand{\upd}{}

\usepackage[normalem]{ulem}

\newcommand{\Dstar}{D^{*\pm}}
\newcommand{\sigvis}{\sigma_{\rm vis}}
\newcommand{\sigred}{\sigma_{\rm red}^{c\bar c}}
\newcommand{\Ehad}{E^{\rm HAD}}
\newcommand{\Eff}{E^{{\rm NLO}\otimes{\rm FF} }}
\newcommand{\qc}{{ c}}
\newcommand{\qq}{{ q}}
\newcommand{\qac}{{ \bar{c} }}
\newcommand{\qaq}{{ \bar{q} }}

\newcommand{\powheg}{\texttt{POWHEG}}
\newcommand{\hvqdis}{\texttt{HVQDIS}}
\newcommand{\lhapdf}{\texttt{LHAPDF}}
\newcommand{\pythia}{\texttt{PYTHIA8}}
\newcommand{\pwgbox}{\texttt{POWHEG BOX}}
\newcommand{\powhegpythia}{\texttt{POWHEG+PYTHIA8}}

\graphicspath{{./figs/}{../figs/}}
\DeclareGraphicsExtensions{.pdf}

\usepackage{pslatex}
\usepackage{txfonts}
\usepackage[latin1]{inputenc}
\usepackage[T1]{fontenc}

\begin{document}
\begin{titlepage}
\thispagestyle{empty}

\begin{center}
  {\bf \Large
    Charm production in deep-inelastic scattering at HERA \\[1ex]
    with NLO QCD matched to a parton shower
  }
  \vspace{1.25cm}

 {\large
   S.~Castro$^{\, a}$,
   C.~Del~Pio$^{\, b}$,
   A.~Kardos$^{\, c,a}$
   and
   S.~Moch$^{\, d}$
   \\
 }
 \vspace{1.25cm}
 {\it
   $^a$Institute for Theoretical Physics, ELTE E\"otv\"os Lor\'and University\\
   P\'azm\'any P\'eter 1/A, H--1117 Budapest, Hungary\\
   \vspace{0.2cm}
   $^b$Physics Division, Brookhaven National Laboratory\\
   Upton, NY 11973, USA\\
   \vspace{0.2cm}
   $^c$Department of Experimental Physics, Institute of Physics, \\
   Faculty of Science and Technology, University of Debrecen \\
   4010 Debrecen, PO Box 105, Hungary\\
   \vspace{0.2cm}
   $^d$II. Institut f\"ur Theoretische Physik, Universit\"at Hamburg \\
   Luruper Chaussee 149, D--22761 Hamburg, Germany \\
 }
  \vspace{1.4cm}
  \large {\bf Abstract}
  \vspace{-0.2cm}
\end{center}

  We present hadron-level predictions for $\Dstar$ production in deep-inelastic scattering at the
  HERA collider at next-to-leading order (NLO) in QCD matched to \pythia\ with the \powheg\ method.
  We compare the combined H1+ZEUS measurements of the $\Dstar$ cross sections with these predictions
  and with the NLO QCD fixed-order \hvqdis\ program, in which the charm quarks are turned into
  $\Dstar$ mesons using a fragmentation function. We calculate theoretical uncertainties from
  the scale, charm-quark mass, and matching variations. We obtain the factors that extrapolate the
  visible $\Dstar$ cross sections to the reduced charm cross section and redetermine it with
  the $\Dstar$ double-differential data.
  The hadron-level extrapolation factors are larger than those with the fragmentation function by up
  to \upd{$27$\%} at low $y$, mainly due to hadronization and the parton shower. In several bins\upd{, mostly in}
  \upd{the lowest $y$ bins,} the difference exceeds the extrapolation uncertainties of both calculations.

\end{titlepage}

\newpage
\setcounter{footnote}{0}
\setcounter{page}{1}

\section{Introduction}
\label{sec:intro}

Heavy-quark production is an important process to study in deep-inelastic scattering (DIS).
At the HERA collider both the H1 and ZEUS collaborations analyzed the charm
quark through reconstructing $\Dstar$ mesons~\cite{H1:2011unn,ZEUS:2013sym} and combined
the measurements~\cite{H1:2015dma}. The combined charm and beauty cross sections were
used to determine the heavy-quark masses~\cite{H1:2012xnw,H1:2018flt}, which are fundamental
parameters in the Standard Model. Charm-quark pair production also serves as input to
parton distribution function (PDF) determination~\cite{H1:2012xnw,H1:2018flt}: in fact,
at leading order a charm-quark pair is produced in photon-gluon fusion, which is
directly sensitive to the gluon density in the initial-state hadron. 

QCD analyses use the reduced charm cross section, $\sigred$, at reference points in Bjorken 
$x$ and $Q^2$. This quantity is not directly obtained in the experiments,
because $\Dstar$ measurements cover only part of the phase space: cross sections are
measured in limited ranges of pseudorapidity and transverse momentum of the reconstructed
$\Dstar$ meson, the visible phase space~\cite{H1:2011unn,ZEUS:2013sym,H1:2015dma}.
The reduced charm cross section is obtained by multiplying the measured visible
double-differential cross section with an extrapolation factor from common theory:
the ratio of the predicted reduced to the visible double-differential cross section
in each bin of the measurement~\cite[Eq.~(3)]{H1:2018flt}. In Ref.~\cite{H1:2018flt}
the \hvqdis\ program~\cite{Harris:1995tu} was used for the theory input. The program
provided the visible $\Dstar$ and reduced charm cross sections at next-to-leading order (NLO) in QCD, in the
fixed-flavor-number scheme. The $\Dstar$ predictions were obtained from charm-quark
production using a non-perturbative fragmentation function~\cite{H1:2012xnw}. The
uncertainties of these extrapolation factors were estimated by varying the parameters
of the calculation and are stated to ``cover potential deviations from the unknown
`true' QCD result''~\cite{H1:2018flt}.

Whether these uncertainties cover the effects of a more complete
description of the final state can be tested with hadron-level
predictions at NLO QCD. In the theory predictions of
Ref.~\cite{H1:2018flt}, the charm quark is turned into a $\Dstar$
meson in a single step by the non-perturbative fragmentation function.
Radiation beyond NLO QCD and hadronization enter only through the
fitted parameters of the fragmentation function. As pointed out in
Ref.~\cite{H1:2012xnw}, the fragmentation softens with increasing
center-of-mass energy of the photon-parton system. This dependence is
accounted for by a different value of the fragmentation parameter in
each of three ranges of the center-of-mass energy. 

Instead of using fitted
parameters, these
evolution effects can be described with a parton shower and hadronization model. The \powheg\
method~\cite{Nason:2004rx,Frixione:2007vw} matches the parton shower
to the NLO QCD fixed-order calculation. Heavy-quark pair production in DIS is implemented in
Ref.~\cite{Castro:2026xyr} with the gluon- and quark-initiated
channels and, in contrast to \hvqdis, with the full dependence on the
azimuthal angle between the lepton and the heavy-quark planes. Using
this implementation with \pythia~\cite{Bierlich:2022pfr} for the
parton shower and hadronization with the Monash
tune~\cite{Skands:2014pea}, we can compute the extrapolation factor at the
hadron level.

In this paper, we redetermine the reduced charm cross section from the
double-differential $\Dstar$ data using extrapolation factors at the
hadron level. Because the overall normalization cancels in the
extrapolation factors, we first test the hadron-level predictions
obtained using the implementation of Ref.~\cite{Castro:2026xyr} by
comparing the shapes of the visible $\Dstar$ cross sections with the
combined H1 and ZEUS data~\cite{H1:2015dma} and with \hvqdis. For all
the bins of the double-differential measurement of
Ref.~\cite{H1:2015dma}, we calculate the extrapolation factors
obtained at the hadron level and with the fragmentation function and
compare them. Then we analyze the extrapolation factors at four
stages: at fixed order, after \powheg's hardest emission, after the
parton shower with \pythia, and finally after hadronization. 

We test whether the uncertainties of the extrapolation factors of
Ref.~\cite{H1:2018flt} cover the difference between the extrapolation
factors obtained at the hadron level and with the fragmentation
function. The uncertainty in the difference of the extrapolation
factors involves the variation of the renormalization and
factorization scales, the \powheg\ matching uncertainty, and the
charm-quark mass variation. To better understand the role of
hadronization in the difference, we perform a scan of the $r_c$
parameter in the Lund-Bowler
function~\cite{Andersson:1983ia,Bowler:1981sb} to find the value that
best describes the measured $z(\Dstar)$ distribution, compare against
the Monash tune, and study the effect if the Peterson
function~\cite{Peterson:1982ak} is used instead. Finally, we
redetermine $\sigred$ using the extrapolation factors obtained at the
hadron level. As a control, we also obtain $\sigred$ from the
extrapolation factors calculated with the fragmentation function and
compare it with both our hadron-level result and the published
one~\cite{H1:2018flt}. Section~\ref{sec:theory} describes the two
calculations, Sec.~\ref{sec:setup} the setup and the uncertainties,
Sec.~\ref{sec:results} the results, and Sec.~\ref{sec:conclusions} our
conclusions.

\section{Theoretical framework}
\label{sec:theory}

\subsection{NLO QCD matched to a parton shower}
\label{sec:powheg}

A charm pair in DIS is produced at leading order by photon-gluon fusion:
the lepton scatters off a gluon of the proton via a virtual photon exchange,
$e^{-}\,g\to e^{-}\,\qc\,\qac$. The real-emission corrections comprise both the
gluon-initiated channel, $e^{-}\,g\to e^{-}\,\qc\,\qac\,g$, and the quark-initiated
channels, $e^{-}\,\qq\to e^{-}\,\qc\,\qac\,\qq$ and $e^{-}\,\qaq\to e^{-}\,\qc\,\qac\,\qaq$.
All squared matrix elements are computed for the full lepton-parton process in the
spinor-helicity formalism~\cite{Castro:2026xyr}, so that the dependence on the azimuthal angle
between the lepton and the heavy-quark planes is kept. In the quark-initiated
processes, the photon can couple to the light- and heavy-quark lines. When
the photon is coupled to the light-quark line, the contribution is infrared finite
when $Q^2 > 0$ and does not need any subtraction term. The interference term vanishes in the total cross section,
but gives a non-zero contribution to distributions~\cite[Sec.~4.1]{Harris:1995tu}.
The virtual correction to $e^{-}\,g\to e^{-}\,\qc\,\qac$ is also calculated
with the spinor-helicity formalism~\cite{Castro:2026xyr}, with the full
azimuthal dependence retained, the master integrals substituted, and the
coefficients of the function basis (logarithms, dilogarithms, and constants)
simplified. The charm quark is considered massive in the fixed-flavor-number
scheme with three massless quark flavors: the proton contains only the gluon
and the three massless quark flavors, and the massive charm quark is produced
in the hard process.

To match the NLO QCD calculation to a parton shower, we use the \powheg\
method~\cite{Nason:2004rx,Frixione:2007vw}, in which the hardest
emission is generated with the Sudakov form factor. Subsequently, softer
emissions are generated by the parton shower. The method keeps NLO
accuracy for inclusive observables while giving theory predictions at
the hadron level. The \powheg\ method is used through its numerical
implementation in the \pwgbox~\cite{Alioli:2010xd}, which uses FKS
subtraction~\cite{Frixione:1995ms}, for heavy-quark pair production in
DIS~\cite{Castro:2026xyr}, as for heavy-quark
hadroproduction~\cite{Frixione:2007nw}. The original initial-state
momentum mapping of the \pwgbox\ changes the momenta of initial- and
final-state particles, which is inconsistent for a collider
configuration with fixed incoming-lepton energy. Also, changing the
final-state lepton momentum results in uncontrolled higher-order terms
in the Sudakov form factor~\cite{Banfi:2023mhz} and changes the cross
section with $Q^2$ cuts between the NLO and NLO+PS
calculation~\cite{Buonocore:2024pdv}. In Ref.~\cite{Castro:2026xyr},
we therefore extended the mapping of Ref.~\cite{Buonocore:2024pdv},
which preserves $x$ and $Q^2$, to a massive quark pair, by
also preserving its invariant mass. 

In the \powheg\ method we
exponentiate only the soft and collinear region by splitting the
real-emission contribution into a singular and a remnant part with a
suitably chosen damping factor. While the singular part, $R^{\rm sing}$, is
exponentiated, the other part, $R^{\rm remn}$, generates remnant events at fixed order.
With the damping factor $F$, we have:
\begin{align}
  \label{eq:damping}
  R &= R^{\rm sing} + R^{\rm remn}
  \,,
  \quad
  R^{\rm sing} = F R
  \,,\quad
  F = \frac{h_d^2}{h_d^2 + p_T^2}
  \,,
\end{align}
where $p_T$ is the extra parton transverse momentum and
$h_d = 2m_c$~\cite[Eq.~(7)]{Castro:2026xyr}; the variation of the parameter $h_d$ gives the
matching uncertainty (Sec.~\ref{sec:variations}).

To include parton shower and hadronization effects, we use
\pythia~\cite{Bierlich:2022pfr}, version 8.316, with the Monash
tune~\cite{Skands:2014pea}. The shower keeps the NLO accuracy of the
inclusive observables by starting at the transverse momentum of the
hardest emission, producing only softer radiation. To keep the
final-state lepton kinematics intact, the space-like shower uses
dipole recoil~\cite{Banfi:2023mhz,Cabouat:2017rzi} instead of the
default recoil scheme. The \pythia\ shower can also produce additional
charm quarks, by gluon splitting in the final state and by flavor
excitation in the initial state; events with additional charm quarks
make up \upd{$0.4$\%} of the cross section. In the HERA result, the
data were corrected to the Born level keeping a running
$\alpha_{\rm em}$. Furthermore, to be consistent with the data, the QED shower is
turned off. Finally, the hadronization is performed using the Lund string
model~\cite{Andersson:1983ia}, with the charm quark fragmentation
modeled using the Lund-Bowler function~\cite{Bowler:1981sb} with the
Monash tune default $r_c = 1.32$ constrained by $e^+\,e^-$ data.
Because the charm quark hadronizes together with several other partons
to which it is color-connected, the produced $\Dstar$ does not carry a
fixed fraction of the charm quark's momentum.

\subsection{NLO QCD with fragmentation functions}
\label{sec:hvqdis}

\hvqdis~\cite{Harris:1995tu} gives fully differential NLO QCD results
for heavy-quark pair production in DIS; the program is built on the
calculations of
Refs.~\cite{Laenen:1992zk,Laenen:1992xs,Riemersma:1994hv}. It also
uses the fixed-flavor-number scheme with three massless flavors for
charm pair production and contains the gluon- and quark-initiated
channels. The program includes both cases: when the virtual photon is
coupled to the heavy quark and when it is coupled to the light quark.
While in our \pwgbox\ implementation the lepton is part of the matrix
element and all azimuthal correlations are retained, \hvqdis\
calculates photon-parton cross sections projected onto the
longitudinal and transverse components, and combines them with the
corresponding lepton factors. This averages over the azimuthal angle
between the lepton and the heavy-quark planes.

In the \hvqdis\ program we use the fragmentation model of Ref.~\cite{H1:2012xnw},
which is the one used in Refs.~\cite{H1:2015dma,H1:2018flt}. The $\Dstar$ meson
emerges through fragmentation by taking a fraction $z$ of the original
charm-quark momentum in the center-of-mass system of the virtual photon and
the proton. The longitudinal momentum fraction is determined by using the
Kartvelishvili function $f(z)\propto z^{\alpha_K}(1-z)$~\cite{Kartvelishvili:1977pi}.
To take into account the softening as the photon-parton center-of-mass
energy $\sqrt{\hat{s}}$ increases, $\alpha_K$ is defined with different
values, depending on the region: 6.1, 3.3, and 2.67 for $\hat s \le \hat s_1$,
$\hat s_1 < \hat s \le \hat s_2$, and $\hat s > \hat s_2$, respectively, with
$\hat s_1 = 70$~GeV$^2$ and $\hat s_2 = 324$~GeV$^2$. The $\alpha_K$
values come from the HERA measurements~\cite{H1:2008nbh,ZEUS:2008axw}. To
simulate transverse fragmentation, a transverse momentum $k_T$
relative to the charm-quark direction is added to the $\Dstar$ meson,
with $\langle k_T\rangle = 0.35$~GeV from $e^+e^-$ data~\cite{H1:2012xnw}.
The $\Dstar$ meson is fully aligned with the charm quark up to $k_T$ and
no color connection is taken into account. The softening effect with
increasing center-of-mass energy is modeled by three different values
instead of a continuous evolution and the used values were fitted to HERA
$\Dstar$ data. In contrast, the \pythia\ parameters of Sec.~\ref{sec:powheg}
come from $e^+e^-$ data.

With \hvqdis\ we obtain two families of curves: in the first, central one we use
the parameter set used for the extrapolation from Ref.~\cite{H1:2018flt}. The
second is a customized set following Ref.~\cite{H1:2015dma}. The customized
set uses a renormalization scale halved while keeping the factorization scale
the same, and uses $\hat s_1 = 30$~GeV$^2$ and $m_c = 1.4$~GeV. This is an
``a posteriori adjustment of theory parameters'' to the $\Dstar$ data, which
describes them best, but it ``is not a prediction''~\cite{H1:2015dma}; we
show it for comparison only. The uncertainty of the \hvqdis\ predictions
follows Ref.~\cite{H1:2015dma}, without the variation of $\alpha_s$
(Sec.~\ref{sec:setup}).

\subsection{Normalization and beauty}
\label{sec:norm}

Both predictions are normalized to the measured fragmentation fraction
$f(c \to D^{*+}) = 0.2287$~\cite{H1:2015dma}. This is needed because
\pythia\ produces $\Dstar$ mesons with its own yield, while \hvqdis\ multiplies
the cross section by the measured fragmentation fraction. \pythia\ produces
\upd{$0.2010$} $D^{*+}$ per charm quark
of the hard process ($\Dstar$ cross section over twice the $c\bar c$ cross section),
so its prediction is scaled by
\upd{$0.2287/0.2010 = 1.138$}. The scaling changes only the normalization;
the kinematics remain the same. $\Dstar$ counts both charges. With
the same normalization in both calculations, it cancels in the
ratio of the extrapolation factors, so we can directly compare
how the two calculations distribute $\Dstar$ mesons in $\eta$
and $p_T$.

$\Dstar$ mesons are also produced in $b$-hadron decays. When $\Dstar$
production is measured, these contributions are included. To compare
to data, we need to include these beside the $\Dstar$ yield from $c\bar c$.
In the visible cross section, the $\Dstar$ content coming from
$b$-hadrons is $1.2$\% per bin (median) with the largest being
$6.9$\%. To get rid of the $b$-hadron contamination, we need to calculate
the $\Dstar$ production from $b\bar b$ creation. Because we do not
have access to the \hvqdis\ version with the $b\to\Dstar$ fragmentation,
we use our \powhegpythia\ framework in the three-flavor scheme with
$m_b = 4.75$~GeV. The scale $\mu_0$ and the damping $h_d$ are defined
as for charm, with $m_b$ in place of $m_c$, i.e.
$\mu_0 = \sqrt{Q^2 + 4m_b^2}$ and $h_d = 2m_b$. As in the case of
charm production, we rescale the
yield with the experimental measurement: $f(b \to \Dstar) = 0.173$~\cite{H1:2015dma};
\pythia\ produces \upd{0.2600} $\Dstar$ per $b$ quark, so its prediction
is scaled by \upd{$0.173/0.2600 = 0.665$}. To get the reduced charm cross
section, we use the same $b\bar b$ cross section to subtract from
the data, while for the extrapolation factors and their ratio we
use the $c\bar c$ contributions only.

\subsection{Reduced cross section and extrapolation}
\label{sec:Efactor}

The reduced charm cross section is defined as~\cite{H1:2018flt}
\begin{align}
  \sigred &= \frac{{\rm d}^2\sigma^{c\bar c}}
                  {{\rm d}x\,{\rm d}Q^2}\,
  \frac{x\,Q^4}
       {2\pi\alpha_{\rm em}^2(Q^2)\,[1+(1-y)^2]}
  =
  F_2^{c\bar c} - \frac{y^2}{1+(1-y)^2}\,F_L^{c\bar c}
  \,,
  \label{eq:sigred}
\end{align}
with $Z$ exchange and the $\gamma\,Z$ interference terms neglected.
In each bin $b$ of the double-differential measurement, it is
obtained following Ref.~\cite[Eq.~(3)]{H1:2018flt} at a reference
point $(x_b, Q^2_b)$ using the combined measurement~\cite{H1:2015dma}
as
\begin{align}
  \sigred(x_b, Q^2_b) &=
    \left(
      \sigma_{{\rm vis},b} - \sigma_{{\rm vis},b}^{b\bar b}
    \right) E_b
  \,,
  \qquad
  E_b = \frac{\sigma_{\rm red}^{c\bar c,\,{\rm th}}(x_b, Q^2_b)}
             {\sigma_{{\rm vis},b}^{\rm th}}
  \,,
  \label{eq:extrapolation}
\end{align}
where $\sigma_{{\rm vis},b}^{b\bar b}$ is the beauty contribution to
$\Dstar$ production as discussed in Sec.~\ref{sec:norm}.
Reference~\cite{H1:2018flt} did not extrapolate the bins of
Ref.~\cite{H1:2015dma}, so we assign to each bin one of the points at
which Ref.~\cite{H1:2018flt} gives $\sigred$. Above
$Q^2 = 5.5$~GeV$^2$, these are the reference points of
Ref.~\cite{ZEUS:2013sym}, whose bins coincide with those of
Ref.~\cite{H1:2015dma}. In the two lowest $Q^2$ intervals, we take the
$Q^2$ value inside the interval and the $x$ value closest in $\log y$
to the geometric center of the $y$ bin. Each point lies inside its bin,
except at $Q^2 = 5$~GeV$^2$, $0.32 < y < 0.7$, where the closest point
is at $y = 0.706$, $x = 7 \times 10^{-5}$. For the
\powheg\ approach, $E_b$ is the $\Ehad_b$ obtained with the numerator
being the parton-level NLO reduced cross section calculated with
the \pwgbox, while the denominator is the visible $\Dstar$ cross
section obtained at the hadron level. For the fragmentation function
approach, $E_b$ is $\Eff_b$ with the parton-level NLO reduced charm
cross section in the numerator obtained with \hvqdis\ and in the
denominator we have the visible $\Dstar$ cross section obtained
with the \hvqdis\ program from the charm cross section convolved
with the fragmentation function. The ratio of the two factors reads
\begin{align}
  \frac{\Ehad_b}{\Eff_b}
  = \frac{\sigma_{\rm red}^{c\bar c,\,{\rm NLO,\,\powheg}}(x_b, Q^2_b)}
         {\sigma_{\rm red}^{c\bar c,\,{\rm NLO,\,\hvqdis}}(x_b, Q^2_b)}
    \,
    \frac{\sigma_{{\rm vis},b}^{\rm NLO\otimes FF}}
         {\sigma_{{\rm vis},b}^{\rm HAD}}
  \,,
  \label{eq:Eratio}
\end{align}
where the first factor is expected to be one because it is the ratio
of the reduced charm cross sections obtained with the two programs
calculated at fixed order by integrating over the partonic phase
space, hence azimuthal averaging effects are absent, and because both
programs use the same inputs. The extrapolation ratio therefore compares the visible cross
sections.

\section{Setup}
\label{sec:setup}

We perform our study at the HERA center-of-mass energy of
$\sqrt{s} = 318$~GeV with $E_p = 920$~GeV proton and $E_e = 27.5$~GeV
electron beam energy, respectively. We compare against the combined H1
and ZEUS $\Dstar$ cross sections~\cite{H1:2015dma}: at the
single-differential level with respect to the transverse momentum
($p_T(\Dstar)$), the pseudorapidity ($\eta(\Dstar)$), inelasticity
($z(\Dstar)$) of the $\Dstar$, and the two DIS observables, $Q^2$ and
$y$. At the double-differential level 39 bins were defined in $Q^2$
and $y$, which are also used to determine the extrapolation factors.
The HERA measurements were done on part of the full phase space, the
visible one defined in Table~\ref{tab:cuts}. The inelasticity of the
$\Dstar$ is the fraction of the photon energy carried by the $\Dstar$
in the proton rest frame~\cite{ZEUS:2013sym}, defined as:
\begin{align}
  z(\Dstar) = \frac{E(\Dstar) - p_z(\Dstar)}{2 E_e y}
  \,,
\end{align}
where the energies and momenta correspond to the ones in the laboratory frame.
The HERA data we use were corrected to the QED Born level with a running $\alpha_{\rm em}$,
and include the $\Dstar$ contribution from $b$-hadron decays.

\begin{table}[t!]
  \begin{center}
    \begin{tabular}{lcc}
    \hline
                     & single-differential & double-differential \\
    \hline
    $Q^2$ [GeV$^2$]     & 5--1000    & 1.5--1000 \\
    $y$                 & 0.02--0.7  & 0.02--0.7 \\
    $p_T(\Dstar)$ [GeV] & $> 1.5$    & $> 1.5$   \\
    $|\eta(\Dstar)|$ &  $< 1.5$      & $< 1.5$   \\
    \hline
  \end{tabular}
  \caption{\small
    \label{tab:cuts}
    Visible phase space of the single- and double-differential $\Dstar$ cross sections of
    Ref.~\cite[Table~2]{H1:2015dma}, in the laboratory frame with the proton beam along the $z$ axis.
  }
  \end{center}
\end{table}

Both of the calculations use the same inputs: ABMP16 PDF is used in its three-flavor
scheme variant at NLO, \texttt{ABMP16\_3\_nlo}~\cite{Alekhin:2017kpj,Alekhin:2018pai},
provided by \lhapdf~\cite{Buckley:2014ana} together with its two-loop running strong
coupling. The pole mass of the charm quark is set to $m_c = 1.5$~GeV. We adopted the
scale choice of Ref.~\cite{H1:2015dma}: $\mu_R = \mu_F = \mu_0 = \sqrt{Q^2 + 4m_c^2}$.
Both programs use the same fixed $\alpha_{\rm em}^{(0)}$: $1/\alpha_{\rm em}^{(0)} = 137.04$.
To reinstate the running of the electromagnetic coupling, the events are reweighted
with a factor of $\left(\alpha_{\rm em}(Q^2)/\alpha_{\rm em}^{(0)}\right)^2$,
  \begin{equation}
    \alpha_{\rm em}(Q^2) =
      \frac{\alpha_{\rm em}^{(0)}}
           {1 - \Delta_{\rm lep}(Q^2) - \Delta_{\rm had}(Q^2)}
    \label{eq:alphaem}
    \,,
  \end{equation}
where $\Delta_{\rm lep}$ is the one-loop vacuum polarization of the
three charged leptons with their full mass dependence, and
$\Delta_{\rm had}$ is the hadronic contribution using the
parametrization of Ref.~\cite{Burkhardt:1989ky}; the factor rises from
1.04 at $Q^2 = 1.5$~GeV$^2$ to 1.11 at $1000$~GeV$^2$.
Note that Ref.~\cite{H1:2018flt} used the HERAPDF1.0 PDF set to calculate its
extrapolation factors, while we used the ABMP16 set in both codes.
However, since the two calculations use the common PDF set, the comparison still isolates the
final-state treatment. As an additional check we redetermine $\sigred$
with the fragmentation-function approach and find that it is within
2\% of the published values at the median (ratio: \upd{$0.981$}).

To obtain our hadron-level predictions with \powhegpythia\ we use $2.1\times 10^7$
events for charm-quark and $5\times 10^6$ events for bottom-quark pair production.
The fixed-order prediction for the reduced charm cross section is
obtained during the stage 2 run of the \pwgbox. In both programs it is
filled on a fine grid in $x$ and $Q^2$, $0.05$ in
$\log_{10} Q^2$ and about $0.02$ in $\log_{10} x$, and
interpolated bilinearly to $(x_b, Q^2_b)$; the visible cross sections
are integrated over the bin. In order to have sufficient statistics even in
the high-$Q^2$ bins we use the Born suppression with
\begin{align}
  \left(
    \frac{Q^2}{Q^2 + \Lambda^2}
  \right)^2
  \,,
\end{align}
where $\Lambda^2 = 25$~GeV$^2$ is chosen to even out the statistics
among the $Q^2$ bins. By multiplying the underlying Born phase-space by this factor and by reweighting the events by its inverse,
the normalization of every distribution remains the same but the
statistics move from lower $Q^2$ events to higher $Q^2$ ones. To study
the hadronization variations ($r_c$ scan and the Peterson function)
the same set of events is used, so the effects are measured with
correlated statistics. We furthermore produce two
additional event samples, with $5\times 10^7$ events each, to determine the matching uncertainties.
To measure the variation coming from charm mass effects,
$2.92\times 10^7$ events are generated for each mass value. For the
mass variations and for the matching variation runs a non-default
folding is used with parameters $(2,2,1)$ for the radiation variables. With this
choice the fraction of negative-weight events decreased from 27\% to
17\%, measured in a pilot-run of event generation. We also checked that
this folding choice does not affect the shape or the normalization of
the distributions within the statistical precision.

The uncertainty on the \powhegpythia\ prediction is estimated with the usual
seven-point variation of the renormalization and the factorization
scales by a factor of two, obtained by
reweighting each event. 
Variations of the
scales in the Sudakov form factor and in the \pythia\ shower are not
included. The matching uncertainty is obtained by calculating the
$h_d = 4m_c$, $h_d=m_c$, and the central
$h_d = 2m_c$ cases, and taking, in each bin, the upper- and
lower-bounding envelope of these predictions. The obtained uncertainty
is added in quadrature to the scale envelope, separately upward and
downward. The same method is used for the charm-mass uncertainty
including separate samples with $m_c = 1.35$~GeV and $m_c = 1.65$~GeV.

For the \hvqdis\ program we follow the variations of
Ref.~\cite{H1:2015dma} without varying the strong coupling: the
renormalization and factorization scales are varied independently by a
factor of two; the charm-quark mass, the fragmentation parameters, and
the fragmentation fraction are varied within the ranges of
Ref.~\cite{H1:2015dma}. The largest shift of each source in each
direction is taken and added in quadrature, separately upward and
downward, for the bands of the visible cross sections. To compare the
two calculations, we build the ratio of the extrapolation factors for each unphysical scale setting and take the envelope
of these ratios. In this way, the common effects largely drop
out. The matching uncertainty, present only in the \powheg\ calculation
and affecting $\Ehad$, and the charm-quark-mass uncertainty, with both
calculations at the same charm-quark mass, are added in quadrature to
the scale envelope of the ratios, separately upward and downward. The
effects of hadronization, i.e., the variation of $r_c$ and the use of
the Peterson function instead of the Lund-Bowler function, are not
part of these uncertainties; they are studied separately in
Sec.~\ref{sec:variations}. In the figures, the bands correspond to the
uncertainties discussed above, while the statistical uncertainties of
the predictions are represented by error bars.

\section{Results}
\label{sec:results}

\subsection{Visible \texorpdfstring{$\Dstar$}{D*} cross sections}
\label{sec:dstar}

\begin{figure}[t!]
\begin{center}
\includegraphics[width=8.1cm]{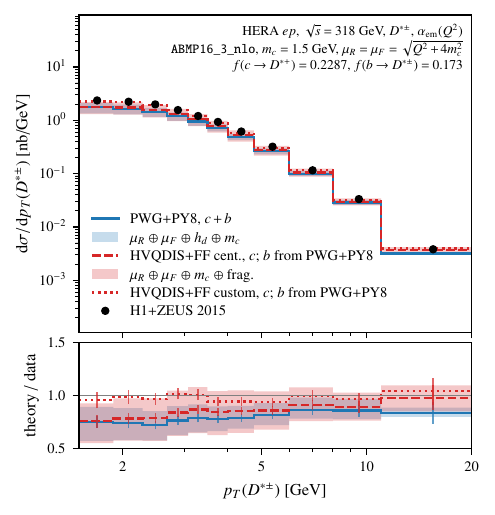}
\includegraphics[width=8.1cm]{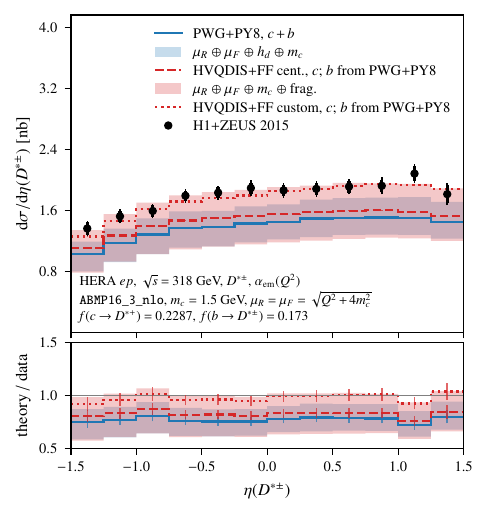}
\caption{\small
  \label{fig:dstar}
  Differential $\Dstar$ cross sections in DIS at HERA in $p_T(\Dstar)$ and $\eta(\Dstar)$
  (H1+ZEUS~\cite{H1:2015dma}), compared with NLO+PS predictions from \powhegpythia\ for charm and beauty
  production and with NLO predictions for charm from \hvqdis\ with Kartvelishvili fragmentation, for the central
  and for the customized parameter set, to which the beauty contribution of \powhegpythia\ is added. The band
  of \powhegpythia\ is the envelope of the seven-point scale variation with the variations of the \powheg\ damping
  parameter and of the charm mass added in quadrature, that of \hvqdis\ the uncertainty
  of~\cite{H1:2015dma} without the $\alpha_s$ variation. The lower panel shows the ratio of the predictions to
  the data.
}
\end{center}
\end{figure}

\begin{figure}[t!]
\begin{center}
\includegraphics[width=8.1cm]{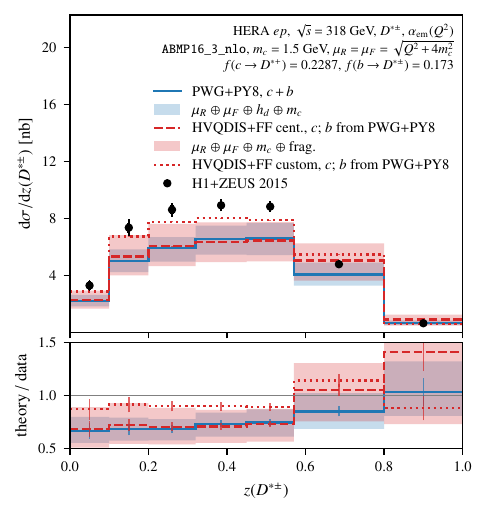}
\includegraphics[width=8.1cm]{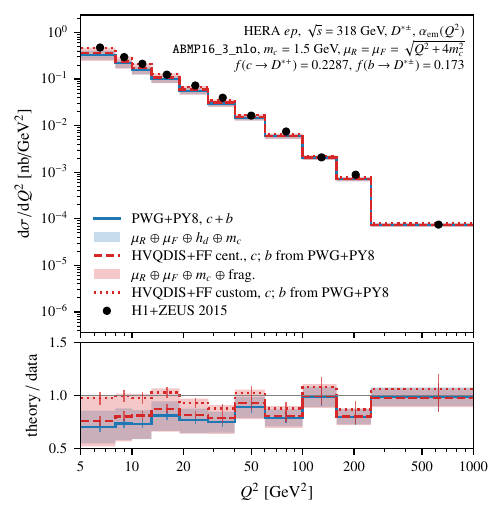}
\caption{\small
  \label{fig:dstar-z-Q2}
  As Fig.~\ref{fig:dstar} for $z(\Dstar)$ and $Q^2$.
}
\end{center}
\end{figure}

\begin{figure}[t!]
\begin{center}
\includegraphics[width=8.1cm]{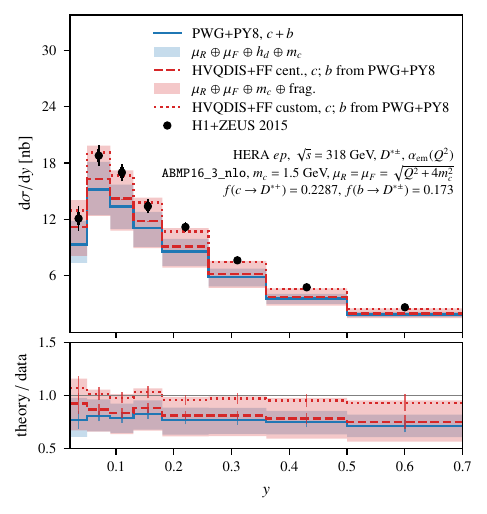}
\caption{\small
  \label{fig:dstar-y}
  As Fig.~\ref{fig:dstar} for $y$.
}
\end{center}
\end{figure}

\begin{figure}[t!]
\begin{center}
\includegraphics[width=16.5cm]{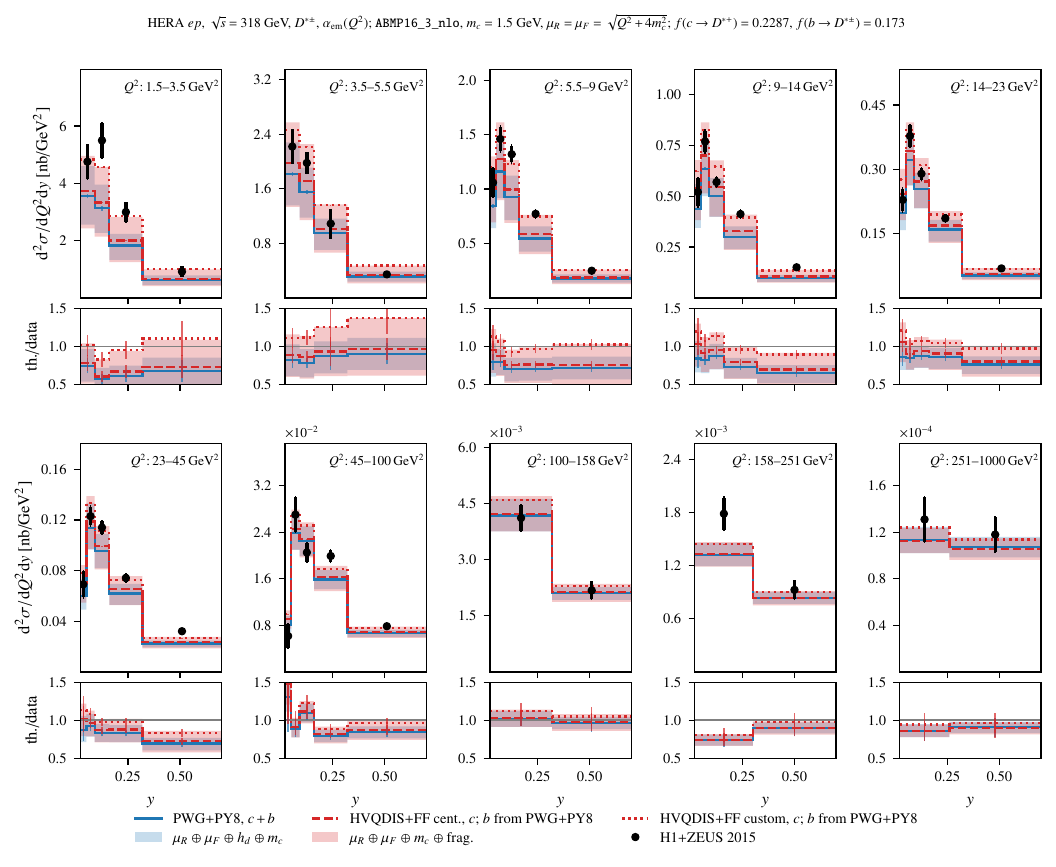}
\caption{\small
  \label{fig:dstar-Q2y}
  Double-differential $\Dstar$ cross section ${\rm d}^2\sigma/{\rm d}Q^2{\rm d}y$ in ten $Q^2$ intervals,
  compared with the predictions of Fig.~\ref{fig:dstar}.
}
\end{center}
\end{figure}

We compare our predictions to the H1+ZEUS combined single- and
double-differential measurements~\cite{H1:2015dma}.
Figure~\ref{fig:dstar} shows the single-differential $p_T(\Dstar)$ and
$\eta(\Dstar)$ distributions; in Fig.~\ref{fig:dstar-z-Q2} the
$z(\Dstar)$ and $Q^2$ distributions are shown; and in
Fig.~\ref{fig:dstar-y} we depict the $y$ distribution.
Figure~\ref{fig:dstar-Q2y} shows the double-differential cross section
in $Q^2$ and $y$. All our $\Dstar$ predictions contain the charm and
beauty contributions. The beauty contribution is calculated with
\powhegpythia. All the charm predictions are normalized to
$f(c \to D^{*+}) = 0.2287$ as described in Sec.~\ref{sec:norm}. Note that the beauty
contribution and the normalization are the same in all the
predictions, so they cannot account for the differences.

To compare the normalization of the predictions with the data, we integrate the measured ${\rm d}\sigma/{\rm d}y$ in Table~7 of
Ref.~\cite{H1:2015dma} over the $y$ bins and obtain
$\sigma_{\rm vis}(\Dstar) = 5.325$~nb. Integrating the other
single-differential distributions of Ref.~\cite{H1:2015dma} gives
slightly larger values, $5.36$--$5.54$~nb. We use the smallest value, so the
comparison below is conservative.
Reference~\cite{H1:2015dma} does not state an uncertainty for the
integrated visible cross section, so we estimate it from Table~7. We
sum the uncertainties over the bins, in quadrature for the
uncorrelated uncertainties, and linearly for the correlated ones.
Since the bin-to-bin correlations are not published, adding the correlated uncertainties linearly gives an upper bound for the correlated uncertainty of the integral. The
uncorrelated and correlated uncertainties have different sources, so
we add the two in quadrature. This gives a total uncertainty of
$5.1$\%, i.e., $\pm 0.27$~nb, which is itself an upper bound.

Table~\ref{tab:sigvis} lists the predicted visible cross sections,
their ratios to the measurement, and their distances from it in units
of this experimental uncertainty, including only the
experimental uncertainty, while the theory uncertainty of each prediction is
given separately by its band.  From the table, we can see that
\powhegpythia\ lies $22$\% below the measurement, which lies outside the uncertainty band. The central prediction is at least $4.4$ standard deviations away from the measured value. The \hvqdis\ central set lies $17$\% below the measurement, at
  least $3.3$ standard deviations away. Its band is wider than that of
  \powhegpythia\ and
  includes the data. Finally, the \hvqdis\ customized set agrees with the measurement within
  $1.5$\%. This is expected, because its parameters were adjusted to
  describe these data (Sec.~\ref{sec:hvqdis}).
The normalization difference does not, however, propagate to the
extrapolation factors, as an overall common factor cancels in the ratio. Only the difference in the shapes of
the distributions matters for $E$.

\begin{table}[t!]
  \begin{center}
    \begin{tabular}{l|c|c|c}
    \hline
     & $\sigvis(\Dstar)$ [nb] & ratio to measurement & distance [$\sigma_{\rm exp}$] \\
    \hline
    H1+ZEUS~\cite{H1:2015dma}  & $5.325 \pm 0.27$         & $1$                        & --- \\
    \powhegpythia\             & \upd{$4.14^{+0.68}_{-0.72}$}   & \upd{$0.778^{+0.127}_{-0.136}$}  & $\ge 4.4$ \; (band edge: $\ge 1.9$) \\
    \hvqdis\ central           & \upd{$4.42^{+0.98}_{-1.07}$}   & $0.830^{+0.185}_{-0.201}$  & $\ge 3.3$ \; (band includes data) \\
    \hvqdis\ customized        & $5.25$                   & $0.985$                    & $\ge 0.3$ \\
    \hline
  \end{tabular}
  \caption{\small
    \label{tab:sigvis}
    Integrated visible $\Dstar$ cross section in the single-differential phase space
    of Table~\ref{tab:cuts}. The measurement is obtained by integrating
    ${\rm d}\sigma/{\rm d}y$ of Ref.~\cite[Table~7]{H1:2015dma}. The $5.1$\% uncertainty
    is an upper bound estimated from the bin uncertainties (see text). The predictions
    include the beauty contribution from \powhegpythia\, with an uncertainty band that includes
     scale, matching, and $m_c$ variations. The uncertainty of
    \hvqdis\ central is the one of Ref.~\cite{H1:2015dma} without $\alpha_s$. The customized set does not have any uncertainty as it is adjusted to these data. The
    distance is $(1-\text{ratio})/0.051$, i.e. it is expressed in units of the experimental uncertainty.
  }
  \end{center}
\end{table}

However, if
a different number of charm quarks or $\Dstar$ is predicted in the visible region
of phase space, the effect will not cancel in the ratio. This can be seen by considering
$\sigvis$ for $\Dstar$ production from charm only and taking the ratio of the
\powhegpythia\ and the \hvqdis\ central predictions, which amounts to \upd{$0.9364\pm0.0020$},
where the uncertainty is statistical. Since we use the same PDF,
charm mass, and unphysical scales, these effects cancel in the ratio
of predictions. We need to identify the origin of the remaining
difference. To do so, we tabulate the various ratios in
Table~\ref{tab:steps}, which shows that the azimuthal average
used in \hvqdis\ is only a $0.4$\% effect, the hardest emission
in \powheg\ \upd{raises the ratio by $0.6$\%}, the parton shower
on top of the hardest emission is \upd{$3$\%}, and the largest effect is
in the difference in how the two methods convert charm quarks to $\Dstar$
mesons: $4$\%. \upd{Apart from the small rise from the hardest emission, each} of the four steps of Table~\ref{tab:steps} reduces the
number of charm quarks or of $\Dstar$ mesons per charm
quark in the visible region\upd{.} As a result, \powhegpythia\ predicts
fewer visible $\Dstar$ mesons  
than the \hvqdis\ program using the Kartvelishvili fragmentation
function. The parametrization
of the Kartvelishvili fragmentation function was fitted to HERA
$\Dstar$ meson data and it is meant to cover both parton shower
and hadronization effects, while charm fragmentation in \pythia\
using the Monash tune is based on $e^+\,e^-$ data (Sec.~\ref{sec:hvqdis}).
Unlike an overall factor, the shower and $\Dstar$ per charm quark step
effects will not cancel in $E$. Because $E\propto 1/\sigvis$, the \upd{$0.936$}
ratio will result in a higher $E$ factor for \powhegpythia\:
\upd{$1/0.936 = 1.068$}, close to the median $E$ ratio of \upd{1.054} over
the 39 bins discussed in Fig.~\ref{fig:E-ratio}, Sec.~\ref{sec:extrapolation}.

\begin{table}[t!]
  \begin{center}
    \begin{tabular}{llc}
    \hline
    step & ratio & factor \\
    \hline
    azimuthal average         & \powheg\ over \hvqdis, fixed order & 0.9963 $\pm$ 0.0002 \\
    $\pm$ 0.0022 \\
    hardest emission          & LHE over fixed order             & \upd{1.0062 $\pm$ 0.0009} \\
    parton shower             & \pythia\ over LHE               & \upd{0.9733 $\pm$ 0.0012} \\
    $\Dstar$ per charm quark & \pythia\ over Kartvelishvili    & \upd{0.9597 $\pm$ 0.0022} \\
    \hline
    product                   & \powhegpythia\ over \hvqdis      & \upd{0.9364 $\pm$ 0.0020} \\
    \hline
  \end{tabular}
  \caption{\small
    \label{tab:steps}
    Ratio of the charm contribution to $\sigvis$ of \powhegpythia\ to the central \hvqdis\ prediction,
    factorized into steps. The first three factors are the ratios of the visible charm quarks, with the single-differential cuts
      of Table~\ref{tab:cuts} applied to each charm quark. The fourth line is the ratio of visible $\Dstar$ per
    visible charm quark. The uncertainties are statistical and the uncertainty of the product is calculated
    from the two visible $\Dstar$ cross sections directly.
  }
  \end{center}
\end{table}

Having analyzed the normalization, we now examine  the difference
in shape between theory and data, using the lower panels of Figs.~\ref{fig:dstar},
\ref{fig:dstar-z-Q2}, and \ref{fig:dstar-y}, where the theory
predictions are divided by the measurement. The ratios of the
$\eta(\Dstar)$ distributions (Fig.~\ref{fig:dstar}) are flat. In the
case of the $p_T(\Dstar)$ distributions (Fig.~\ref{fig:dstar}), the
\powhegpythia\ and \hvqdis\ central set ratios increase with
increasing $p_T$, predicting a harder high-$p_T$ tail. The ratios
change by a similar amount for the two predictions up to $8$~GeV,
suggesting that the effect does not come from the different treatments
of fragmentation. The ratio of the \hvqdis\ customized set remains
flat throughout the range. 

The ratios of the $Q^2$ distributions to
the data (Fig.~\ref{fig:dstar-z-Q2}) also show a mild rise as $Q^2$
increases for both \powhegpythia\ and the \hvqdis\ central set, while
the customized \hvqdis\ set remains flat. The oscillation of the
ratios above $40$~GeV$^2$ is common to all the predictions, so this
effect comes from the data. The $y$ ratios (Fig.~\ref{fig:dstar-y})
decrease for the \hvqdis\ predictions with increasing $y$, while the
ratio of the \powhegpythia\ prediction to the data remains flat \upd{from $y = 0.05$} until
$y = 0.18$, and decreases afterwards\upd{; in the lowest $y$ bin it is lower by about $8$\%}. The \hvqdis\ customized set overshoots the data for low $y$ and then dips below the data above
$0.18$. 

The most dramatic change happens for the $z(\Dstar)$ ratios
(Fig.~\ref{fig:dstar-z-Q2}): the two predictions start below the data and rise with increasing $z$. The change is the largest for the
\hvqdis\ central set: the ratio starts well below one in the first bin
and increases to overshoot the data. The \powhegpythia\ prediction
becomes closest to the data, together with the customized set, in the bin centered at $0.9$. The
customized \hvqdis\ set changes the least, but it also experiences an
alternation in the highest two bins while the other two distributions
rise markedly. From the $z(\Dstar)$ distribution it appears that
\hvqdis\ produces a too hard fragmentation: the $\Dstar$ meson carries a
large fraction of the virtual-photon energy too often. This is
consistent with Table~\ref{tab:steps}, where we found that \hvqdis\
gives more visible $\Dstar$ mesons per visible charm quark than
\powhegpythia\, since harder $\Dstar$ mesons are more likely to
pass the cuts. These distributions suggest that the difference between
the extrapolation factors obtained with different predictions mainly
comes from fragmentation. The effect of hadronization parameters on
the $z(\Dstar)$ distribution is further investigated in
Sec.~\ref{sec:variations}.

\subsection{Extrapolation factor}
\label{sec:extrapolation}

\begin{figure}[t!]
\begin{center}
\includegraphics[width=16.5cm]{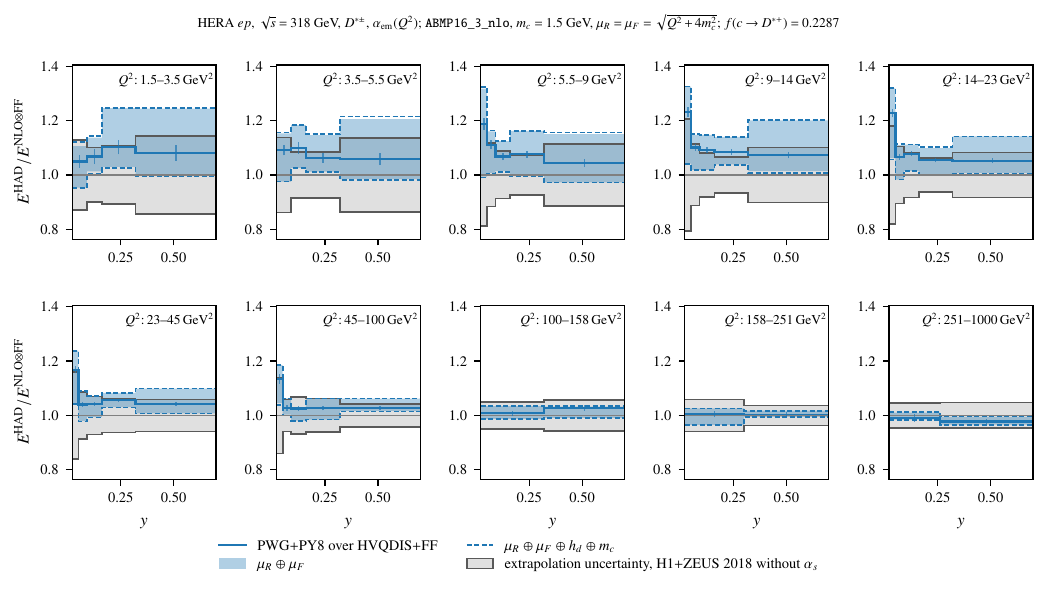}
\caption{\small
  \label{fig:E-ratio}
  Ratio of the extrapolation factors $E = \sigred/\sigvis(\Dstar)$ obtained with \powhegpythia\ and with \hvqdis\
  plus fragmentation function, per bin of the double-differential measurement. A ratio above one raises the
  reduced charm cross section extracted from that bin by the same factor. The colored band is the seven-point
  scale variation, formed bin by bin with both predictions at the same scales; the dashed lines add
  the variation of the \powheg\ damping parameter ($h_d = 4 m_c$ and $m_c$ instead of $2 m_c$) and of the charm
  mass ($m_c = 1.35$ and 1.65~GeV, both predictions at the same mass) in quadrature; the gray band around one
  is the extrapolation uncertainty of the $\Dstar$ input recomputed with the variations of~\cite{H1:2018flt},
  without $\alpha_s$, including the $2.45$\% uncertainty of $f(c \to D^{*+})$.
}
\end{center}
\end{figure}

The reduced charm cross section is obtained using the extrapolation
prescription of Eq.~(\ref{eq:extrapolation}). Parton shower and non-perturbative effects enter the theory prediction through the denominator of the $E_b$ factor. To get the reduced charm cross section the same beauty contribution is subtracted from the data for both \powhegpythia\ and \hvqdis. Because of the treatment of the beauty contribution, the shape and normalization difference between the two extracted reduced charm cross sections can only come from the $\Ehad_b/\Eff_b$ ratio, Eq.~(\ref{eq:Eratio}).
The NLO reduced cross sections in the numerators
agree within statistics, so this ratio is driven by the visible $\Dstar$
cross sections in the double-differential phase space of
Table~\ref{tab:cuts}. We show this ratio in Figure~\ref{fig:E-ratio} for the 39 bins,
as a function of $y$ in each $Q^2$ interval.
For comparison, the integrated
ratio in the single-differential phase space is \upd{$1/0.936 = 1.068$}
(Table~\ref{tab:steps}).

The $\Ehad/\Eff$ ratios
\upd{lie} above one in almost all bins, with a median of \upd{$1.054$}.
This means that \powhegpythia\ gives a reduced charm cross section larger by
about \upd{$5$\%}, in line with the integrated estimate of
Sec.~\ref{sec:dstar}. The ratio follows a clear pattern in $y$ and
$Q^2$, well beyond the statistical uncertainties of at most \upd{$2.8$\%}. It
is largest in the lowest $y$ bin, reaching \upd{$1.273$} at
\upd{$14 < Q^2 < 23$}~GeV$^2$, and decreases with increasing $Q^2$, being compatible with one within \upd{$4$\%} above
$Q^2 = 100$~GeV$^2$ \upd{ and within $2$\% above $158$~GeV$^2$}. \upd{In the two lowest}
\upd{$Q^2$ intervals the ratio lies between $0.99$ and $1.13$, without the pronounced rise in the lowest $y$ bin.}
The values in the different regions are collected in Table~\ref{tab:Eratio}.

The figure shows two uncertainty bands. For each scale setting we take the ratio of $\Ehad$ and
$\Eff$ at the same scales, and the blue band is the envelope of the seven-point scale variations of these
ratios. The dashed lines add the matching and charm-mass variations in
quadrature, which change the band only slightly. The total uncertainty estimated as the median
half-width is about $6$\%. The gray band is the extrapolation
uncertainty of the fragmentation-function approach, recomputed with the
variations of Ref.~\cite{H1:2018flt} in the bins of
Ref.~\cite{H1:2015dma}. For each source, we take the larger relative
shift of $\Eff$ and add the sources in quadrature, which gives a band
symmetric around one. This symmetrization is our choice and it is not specified in
Ref.~\cite{H1:2018flt}. We keep the variation of the fragmentation fraction to
reproduce the published extrapolation uncertainty, although it cancels in the $\Ehad/\Eff$ ratio, as discussed in Sec.~\ref{sec:norm}. The gray band has a median half-width of
$8.5$\% and is widest at low $y$. The transition to \powhegpythia\ moves the
extrapolation factor from $\Eff$ to $\Ehad$, an effect of
\upd{$5.4$\%} at the median, comparable to this uncertainty. Note that in
eight of the 39 bins the ratio lies outside the gray band, with \upd{two} still being within the statistical uncertainty of the edge.

\begin{figure}[t!]
\begin{center}
\includegraphics[width=16.5cm]{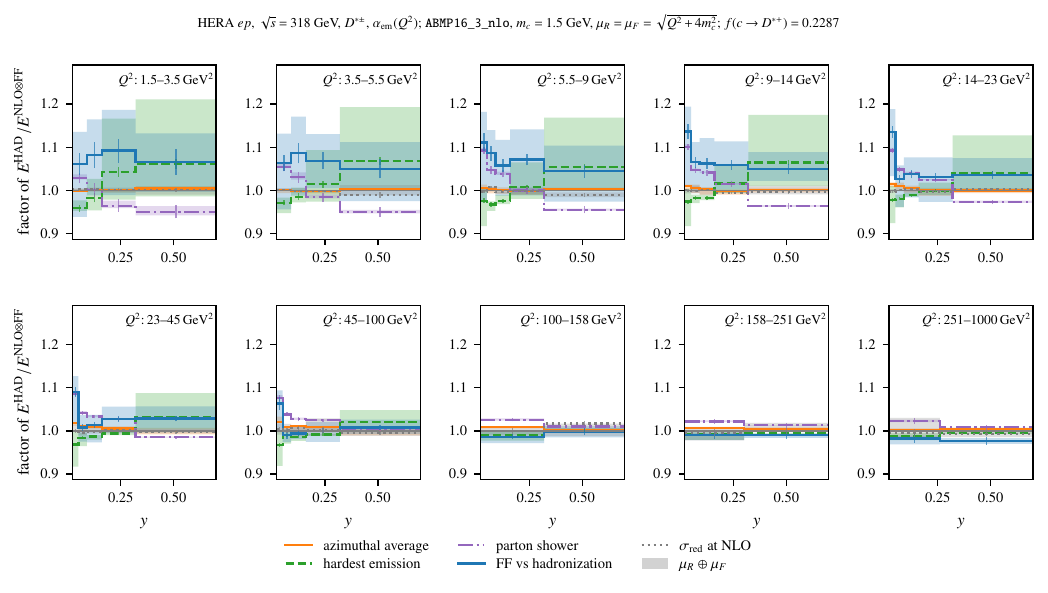}
\caption{\small
  \label{fig:E-ratio-factors}
  Decomposition of the ratio of Fig.~\ref{fig:E-ratio} into the ratio of the NLO reduced cross sections, the
  effect of the average over the lepton azimuth in \hvqdis, the hardest emission of \powheg\, the \pythia\ parton
  shower, and fragmentation against hadronization. Each band is the seven-point scale variation of the factor.
}
\end{center}
\end{figure}

The five separate factors building up the $\Ehad/\Eff$ ratio can be
seen in Fig.~\ref{fig:E-ratio-factors}. Their product is, bin by bin,
the $\Ehad/\Eff$ of Fig.~\ref{fig:E-ratio}. Since
$E_b \propto 1/\sigma_{{\rm vis},b}$, each factor other than $\sigred$
is the inverse of the corresponding row of Table~\ref{tab:steps}. A factor above one thus
means that \powhegpythia\ has fewer visible charm quarks or $\Dstar$
mesons than \hvqdis.
Two factors stay close to one:  the NLO reduced cross
sections, consistent with one within statistics, and the azimuthal
average, which reaches at most $2$\% at low $y$. The hardest emission
and the parton shower have opposite $y$ dependence and largely
compensate each other. The hardest emission lowers the ratio at low
$y$ and raises it at high $y$, and the shower does the reverse. Only
in the lowest $y$ bin \upd{the shower} dominates, raising the ratio by
up to \upd{$12$\%}. The largest factor is fragmentation against
hadronization, which is above one in most bins, reaches up to \upd{$17$\%} at
low $Q^2$ and low $y$, and approaches one above $Q^2 = 45$~GeV$^2$.
This effect is consistent with the harder $z(\Dstar)$
distribution of \hvqdis\ found in Sec.~\ref{sec:dstar}. In the bin
with the largest ratio, \upd{$14 < Q^2 < 23$}~GeV$^2$ and $0.02 < y < 0.05$,
the shower (\upd{$1.111$}) and fragmentation (\upd{$1.145$}) together give the
\upd{$1.273$, with small contributions from} the hardest emission (\upd{$0.990$}) \upd{and the azimuthal average ($1.014$)}. The medians, ranges, and patterns of all factors are listed in Table~\ref{tab:Eratio-factors}.

The decomposition also shows that the width of the scale band in
Fig.~\ref{fig:E-ratio} comes  almost entirely from $\Eff$. The
median half-width of the scale envelope is \upd{$1.5$\%} for $\Ehad$ and
$4.6$\% for $\Eff$ (Table~\ref{tab:Eratio}). The difference is largest in the lowest $y$ bins,
 where $\Ehad/\Eff$ is largest and the band of $\Ehad$ is very narrow, while at high $y$ and low $Q^2$
the two bands are comparable. Note that the scale variations are obtained by reweighting, leaving the
hardest emission and the shower unchanged, and therefore do not include any
variation of the shower or the hadronization.

As we saw,
the difference between $\Ehad$ and $\Eff$ is driven at low $Q^2$ by the fragmentation, with an
additional sizable factor coming from the parton shower for low-$y$
bins. In the following Sec.~\ref{sec:variations}, we investigate the effect of
matching, charm-mass variation, and hadronization on $\Ehad_b$.

\subsection{Model dependence}
\label{sec:variations}

\begin{figure}[t!]
\begin{center}
\includegraphics[width=16.5cm]{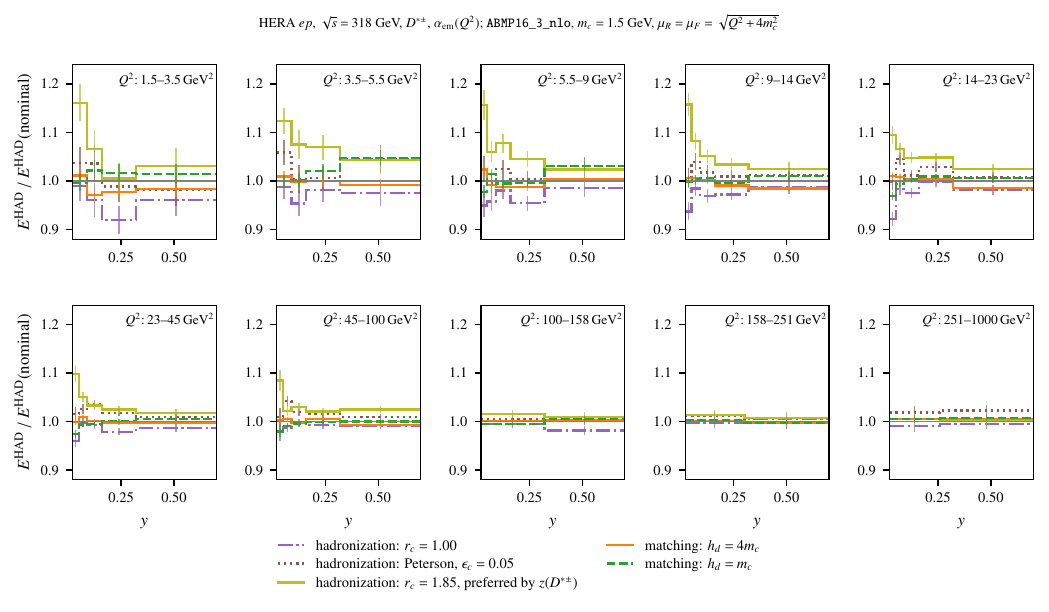}
\caption{\small
  \label{fig:E-ratio-variations}
  Change of the hadron-level extrapolation factor under variations of the \pythia\ charm fragmentation ($r_c = 1.00$
  in the Lund-Bowler function; Peterson function~\cite{Peterson:1982ak} with $\epsilon_c = 0.05$) and of the \powheg\ 
  damping parameter ($h_d = 4 m_c$ and $m_c$ instead of $2 m_c$), and with \upd{$r_c = 1.70$}, the value preferred
  by the measured $z(\Dstar)$ distribution. The matching variation combines two independent pairs of samples,
  $5.0 \times 10^7$ events at each value of $h_d$. Error bars are the statistical errors of the visible cross
  sections of the two samples compared; for the fragmentation variations, which use the same events, they are
  upper bounds.
}
\end{center}
\end{figure}

The matching uncertainty, specific to \powheg, comes from the variation
of the damping parameter $h_d$ of Eq.~(\ref{eq:damping}). We investigate the ratio
$\Ehad(h_d)/\Ehad(2m_c)$ in Fig.~\ref{fig:E-ratio-variations}. Since $\sigred$, the numerator of
the extrapolation factor, is calculated at NLO and does not depend on the
matching, the dependence is introduced only through the denominator.
The ratio becomes the inverse ratio of the visible cross sections:
\begin{align}
  \frac{\Ehad(h_d)}{\Ehad(2m_c)}
  =
  \frac{\sigma^{\rm HAD}_{\rm vis}(2m_c)}{\sigma^{\rm HAD}_{\rm vis}(h_d)}
  \,.
\end{align}
The $h_d$ parameter governs the fraction of the real-emission
contribution that is exponentiated: a smaller parameter exponentiates
less and more emissions are generated by the remnant mechanism. This
changes the kinematics of the hardest emission and the number of
$\Dstar$ mesons produced in the visible phase space. We vary $h_d$
from the central value $2m_c$ to $m_c$ and $4m_c$, using two
additional samples of $5\times 10^{7}$ events each. The overall normalization \upd{changes by less than $0.4$\%},
and $\Ehad$ shifts by \upd{$1.5$\%} at the
median and by at most \upd{$7.9$\%} (\upd{Table~\ref{tab:var-matching-mass}}), \upd{well beyond the statistical uncertainty of $0.7$--$0.8$\% at the median}. The largest shifts occur for
$h_d = m_c$, in the highest $y$ bin at low $Q^2$, where $\Ehad$
increases. At low $y$, $\Ehad$ instead decreases \upd{by up to $5$\%}. This
pattern is opposite to that of $\Ehad/\Eff$. \upd{With $h_d = 4m_c$ the pattern is reversed: $\Ehad$ decreases at high $y$ by up to $6$\%}
\upd{and increases in the lowest $y$ bin by up to $4$\%, far less than the $17$--$27$\% of $\Ehad/\Eff$ there. The} matching \upd{therefore} cannot
account for the difference. 

To determine the effect of the charm-quark mass, both calculations are repeated using two additional mass values: $m_c = 1.35$~GeV and
$m_c = 1.65$~GeV. While the hard process and the unphysical scales use
the varied mass, the charm-quark mass in \pythia\ is kept at $m_c = 1.5$~GeV, so the charm quarks from the event file keep their mass during the shower. This results in the hadronization being
unchanged, as in \hvqdis, where the fragmentation parameters are kept fixed. The mass changes $\sigred$ and $\sigvis$ in
the same direction, so the extrapolation factor $\Ehad$ moves only by
$1$--$2$\% at the median and at most \upd{$9.5$\%}, at low
$Q^2$ and high $y$. Since $\Eff$ moves in the same direction, the ratio $\Ehad/\Eff$
changes by only $1.2$\% at the median and by at most \upd{$4.2$\%}. The mass variation is included in the uncertainty band of
Fig.~\ref{fig:E-ratio} but not shown separately; its effect on
$\sigred$, $\sigvis^{\rm HAD}$, $\Ehad$, and $\Ehad/\Eff$ is
summarized in Table~\ref{tab:var-matching-mass}.  Like the matching, the charm-quark mass variation cannot account for the
difference between $\Ehad$ and $\Eff$.

This leaves the hadronization, as the two calculations differ in the way of
turning charm quarks into $\Dstar$ mesons: in \pythia\ charm quarks
hadronize together with other partons they are color-connected to,
while in the \hvqdis\ program the charm quark is turned into a
$\Dstar$ meson in a single step using the Kartvelishvili fragmentation
function. To see whether a change in hadronization could compensate
for the difference, two different settings for the parameter $r_c$ of the
Lund-Bowler function are compared to the default Monash
tune ($r_c = 1.32$) through the $\Ehad({\rm var})/\Ehad({\rm Monash})$
ratio (Fig.~\ref{fig:E-ratio-variations} and Table~\ref{tab:var-hadronization}). The first one, with $r_c = 1.00$, gives a harder
fragmentation than with the Monash tune.
We then scan seven values of $r_c$ between $1.00$ and $2.00$. The
measured $z(\Dstar)$ distribution \upd{prefers} a softer
fragmentation than the Monash tune. For the shape of $z(\Dstar)$, we find
\upd{$\chi^2 = 1.9$} for $6$ degrees of freedom at \upd{$r_c = 1.70$}, against
\upd{$7.0$} for the Monash value $r_c = 1.32$. A parabola through the
scanned values has its minimum at \upd{$r_c = 1.64$}, with \upd{$1.50$--$1.78$} at
$\chi^2_{\min} + 1$.
The value \upd{$r_c = 1.70$}, which gives a softer fragmentation than the
Monash tune, is our chosen second setting. 

Note that the $p_T(\Dstar)$ distribution also prefers a 
larger $r_c$ value\upd{, with the minimum at $r_c = 1.80$ ($1.62$--$1.99$)}, but in the case of the transverse-momentum distribution the
same effect could be achieved by a different scale choice
\upd{($\mu_F = 2 \mu_0$). The $z(\Dstar)$ shape, in turn, is described with the Monash tune as well by the matching variation}
\upd{$h_d = 4m_c$ ($\chi^2 = 2.4$) as by $r_c = 1.70$, so the $z(\Dstar)$ distribution alone does not separate the charm}
\upd{fragmentation from the matching.} 

Besides the variation of
$r_c$, we consider
the Peterson function with the \pythia\ default
$\epsilon_c = 0.05$ instead of the Lund-Bowler function.
These settings leave the number of $\Dstar$ mesons per charm quark
unchanged within $0.5$\%. They change only how much of the charm-quark
momentum the $\Dstar$ meson receives, which is shown in the mean
$z(\Dstar)$: \upd{$0.430$, $0.422$, and $0.412$} for $r_c = 1.00$, $1.32$,
and \upd{$1.70$}, against $0.406$ in the data. The
 Peterson function gives \upd{nearly the same mean $z(\Dstar)$, $0.423$,} as the Monash tune. Since a softer $\Dstar$ meson fails
the $p_T(\Dstar)$ cut more often, softer fragmentation 
lowers $\sigvis^{\rm HAD}$ and raises $\Ehad$: the visible cross section changes by $+2.2$\% ($r_c = 1.00$), \upd{$-3.1$\%}
(\upd{$r_c = 1.70$}), and \upd{$-1.2$\%} (Peterson function) compared to the
Monash tune value, while the extrapolation factor $\Ehad$ moves in the opposite direction. With \upd{$r_c = 1.70$}, $\Ehad$
increases by up to \upd{$15$\%} in the lowest
$y$ bins below $Q^2 = 100$~GeV$^2$. With $r_c = 1.00$ it decreases,
by up to \upd{$9$\%} in the same region \upd{ and by up to $12$\% at $1.5 < Q^2 < 3.5$~GeV$^2$, $0.09 < y < 0.16$}. The Peterson function shifts
$\Ehad$ by less than \upd{$5$\%} with no clear $y$ pattern. Above
$Q^2 = 100$~GeV$^2$ all settings stay within \upd{$2.5$\%} of the
Monash tune. The low-$y$ region is the most sensitive to these effects: the charm quarks are already soft, so if the $\Dstar$ meson receives a smaller fraction of the charm-quark momentum, it leaves the visible phase space more easily.

The $r_c$ variation \upd{reproduces} the $y$
pattern of $\Ehad/\Eff$, and it is also the
largest, with an effect up to \upd{$15$\%; the matching variation $h_d = 4m_c$ follows the same pattern with at most $4$\%}. Compared to the Monash tune, with \upd{$r_c = 1.70$} the median of $\Ehad/\Eff$ increases from \upd{$1.054$ to $1.084$}, and with the Peterson function to \upd{$1.070$}. Only
 $r_c = 1.00$, which is disfavored by the measured $z(\Dstar)$ distribution, reduces the median to \upd{$1.030$}.  A fragmentation
 consistent with the data therefore increases the difference between
 $\Ehad$ and $\Eff$ instead of removing it.

\begin{figure}[t!]
\begin{center}
\includegraphics[width=8.1cm]{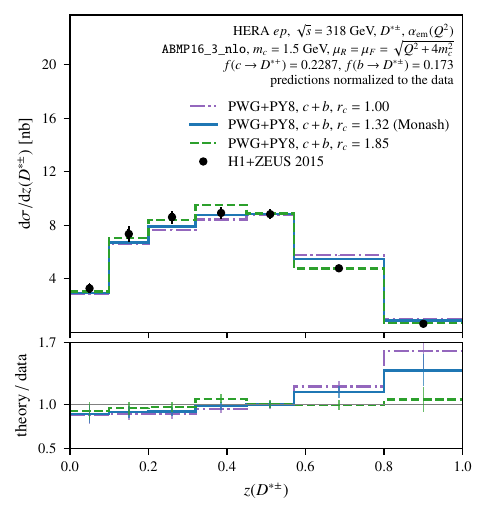}
\includegraphics[width=8.1cm]{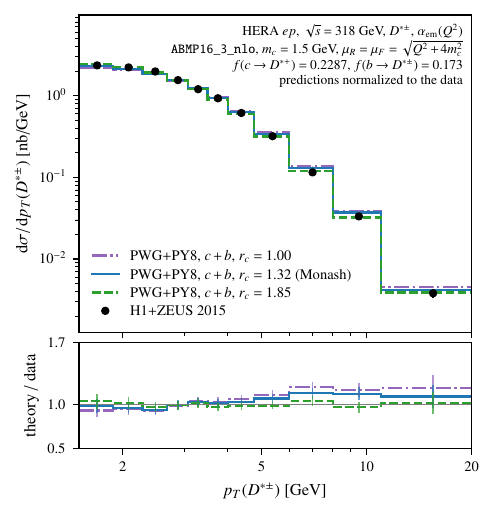}
\caption{\small
  \label{fig:rc-scan}
  Differential $\Dstar$ cross sections in $z(\Dstar)$ and $p_T(\Dstar)$ (H1+ZEUS~\cite{H1:2015dma}) compared with 
  \powhegpythia\ for $r_c = 1.00$, 1.32 (Monash), and \upd{1.70} in the Lund-Bowler function of charm fragmentation in
  \pythia,  each normalized to the integral of the measured distribution in the panel.
  The lower panel shows the ratio of the predictions to the data.
}
\end{center}
\end{figure}

\subsection{Reduced charm cross section}
\label{sec:sigma-red}

\begin{figure}[t!]
\begin{center}
\includegraphics[width=16.5cm]{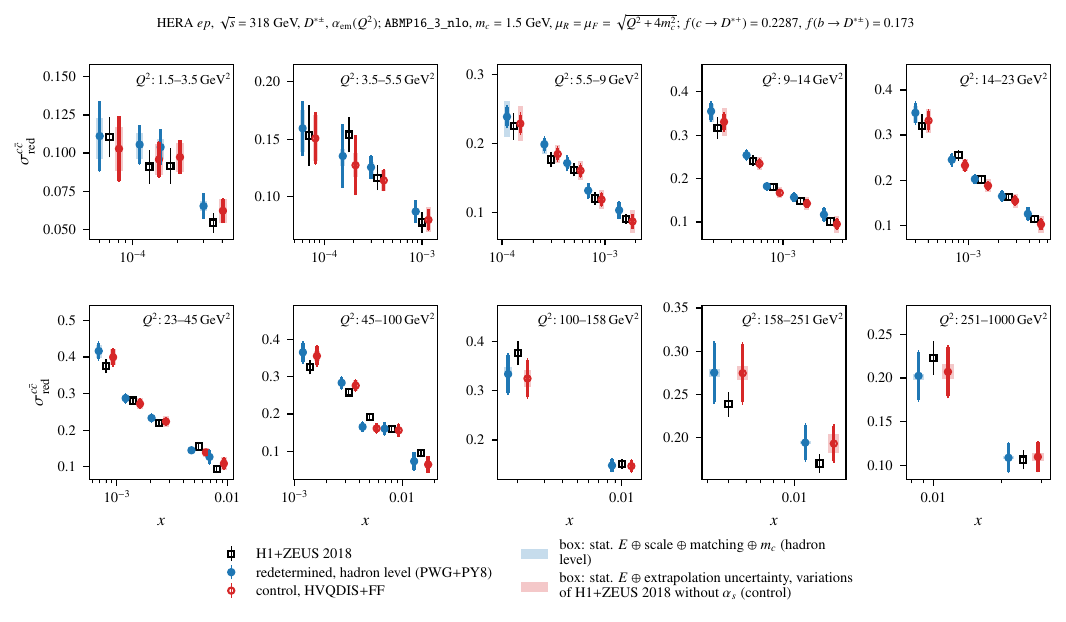}
\caption{\small
  \label{fig:sigma-red}
  Reduced charm cross section obtained from the double-differential $\Dstar$ measurement with the extrapolation
  factor of \powhegpythia\ and, as a control, of \hvqdis, after subtraction of the beauty contribution, compared
  with the published combination~\cite{H1:2018flt} at the same $(x, Q^2)$ points. The inner error bars show the
  uncorrelated uncertainty of the $\Dstar$ measurement, the outer ones its total uncertainty with the
  uncertainty of the beauty subtraction added in quadrature. The boxes show the theory uncertainty of the
  extrapolation, not added to the error bars: the statistical uncertainty of the extrapolation factor and, at
  hadron level, the scale, matching, and charm-mass variations; for the control the extrapolation uncertainty
  recomputed with the variations of~\cite{H1:2018flt}, without $\alpha_s$. The uncertainty of $f(c \to D^{*+})$, $2.45$\%, common to all values,
  is not included.
}
\end{center}
\end{figure}

\begin{figure}[t!]
\begin{center}
\includegraphics[width=16.5cm]{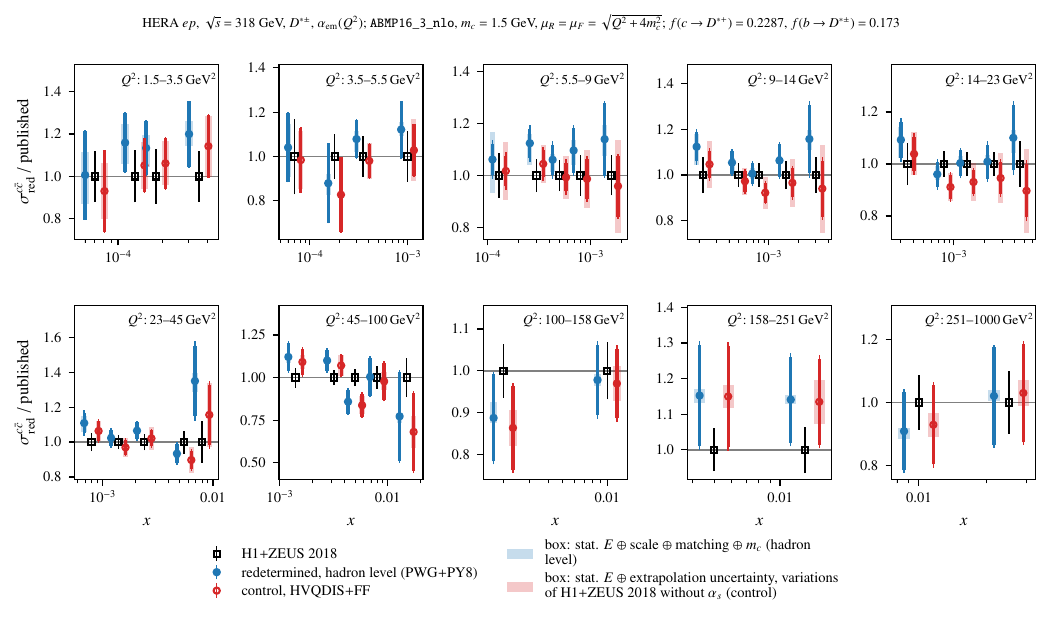}
\caption{\small
  \label{fig:sigma-red-ratio}
  The values of Fig.~\ref{fig:sigma-red} divided by the published ones.
}
\end{center}
\end{figure}

To determine the reduced charm cross section,
Eq.~(\ref{eq:extrapolation}), the beauty contribution of the measured
$\sigvis$ of Ref.~\cite{H1:2015dma} is removed using our
\powhegpythia\ beauty prediction (Sec.~\ref{sec:norm}) and the
difference is multiplied by $\Ehad$. As a control on the procedure,
the same determination is carried out using the \hvqdis\ program and
the Kartvelishvili fragmentation function, with the same fragmentation
parameters as in Ref.~\cite{H1:2018flt}. As already shown in
Sec.~\ref{sec:setup}, the control reproduces the published values
within $2$\% at the median. Above $Q^2 = 100$~GeV$^2$, its median ratio is \upd{$1.001$}. When the \powhegpythia\ determination is compared
with Ref.~\cite{H1:2018flt} (Figs.~\ref{fig:sigma-red} and \ref{fig:sigma-red-ratio}), the ratio is \upd{$1.062$} at the median with a
range of \upd{$0.80$--$1.41$}, and above $1$ in \upd{$29$} bins out of the $39$.
For the \powhegpythia\ determination, the median is $1.065$ below 
$Q^2 = 100$~GeV$^2$ and \upd{$1.010$} above. When summed over all bins, the
\powhegpythia\ determination is \upd{$4.3$\%} above, while the control is
$1.2$\% below Ref.~\cite{H1:2018flt}. The ratio of the \powhegpythia\ 
determination compared with the control is \upd{$1.054$} at
the median with a maximum of \upd{$1.273$}, following the $y$
dependence of Fig.~\ref{fig:E-ratio}. In this ratio the beauty
subtraction cancels, because the same beauty prediction is used in
both cases, and the ratio of the determinations is $\Ehad/\Eff$. The
bin-to-bin spread of the two determinations around each other is
smaller than around the published values. While the published
$\sigred$ is a combination of $D^0$, $D^+$, $\Dstar$, lifetime, and
semi-leptonic measurements, we use the measured $\Dstar$ visible cross
sections of Ref.~\cite{H1:2015dma} only.

The uncertainties are listed in Table~\ref{tab:sigma-red}. The
experimental uncertainty is $9.1$\% at the median with a range from
$5.4$ to $35.4$\%. It comprises the uncertainty of the $\Dstar$ data
(correlated and uncorrelated uncertainties added in quadrature) and
the experimental uncertainty of the fragmentation fraction
$f(b \to \Dstar)$. Because both determinations use the same
experimental data and beauty subtraction, the relative experimental
uncertainty is the same in the two cases. The theory uncertainty of
the \powhegpythia\ redetermination includes the scale, matching, and
charm-mass variations and the statistical uncertainty of the
extrapolation factor, $\Ehad$. The uncertainty amounts to 
\upd{$+2.8/{-}3.4$\%} at the median, and it becomes \upd{$+13.6/{-}16.5$\%} at the
lowest $x$. Hadronization variations are not included; their effect on
$\Ehad$ is discussed in Sec.~\ref{sec:variations}. Variations of the
scales in the Sudakov form factor and in the \pythia\ shower are not
included either (Sec.~\ref{sec:setup}). At the hadron level the
beauty term is also varied with the scales, together with the charm,
contributing to the theory uncertainty. The beauty mass and
fragmentation are not varied, given the size of the contribution:
beauty is $1.2$\% of $\sigvis$ at the median and at most $6.9$\%
(Sec.~\ref{sec:norm}). 

The theory uncertainty of the
control redetermination includes the variations of
Ref.~\cite{H1:2018flt} (Sec.~\ref{sec:extrapolation}) and the
statistical uncertainty of $\Eff$. Excluding the $f(c\to D^{*+})$
uncertainty, it is $8.1$\% at the median with a range from $2.9$ to 
$20.5$\%, \upd{two to three times} the \upd{$+2.8/{-}3.4$\%} of \powhegpythia\, which,
unlike the control, contains no variation of the fragmentation. The 
shift of the $\Ehad/\Eff$ ratio, \upd{$5.4$\%} at the median, exceeds the
theory uncertainty, both upward and downward, of \powhegpythia\ in
$25$ out of the $39$ bins. This is an effect beyond NLO, mainly from
the parton shower and hadronization (Fig.~\ref{fig:E-ratio-factors}),
which are not varied in our uncertainty.

\section{Conclusions}
\label{sec:conclusions}

We redetermined $\sigred$ from the double-differential $\Dstar$ data
of Ref.~\cite{H1:2015dma}, using extrapolation factors at the hadron
level. We used the \pwgbox\ implementation~\cite{Castro:2026xyr} with
\pythia\ and the Monash tune. As a theory control, we used the
\hvqdis\ program with the Kartvelishvili fragmentation function.

The predicted visible $\Dstar$ cross section is \upd{$0.778$} of the
measured one for \powhegpythia\, while it is $0.830$ for the \hvqdis\
central set. Since an overall normalization common to $\sigred$ and
$\sigvis$ cancels in the extrapolation factor, only the shape of the
distributions is important. 
The ratio of the \powhegpythia\ and the
\hvqdis\ central predictions of $\sigvis$ for $\Dstar$ production from 
charm only is \upd{$0.936$}. Unlike the overall normalization, this factor reflects how many $\Dstar$ mesons
fall inside the visible phase space, and it therefore 
persists in the extrapolation factor. The major sources behind this
factor are the fragmentation against hadronization ($4$\%) and the 
parton shower (\upd{$3$\%}), while the azimuthal average and the hardest emission
are minor effects. In fact, the fragmentation of \hvqdis\ is too hard as compared to \pythia, as can
be seen from the $z(\Dstar)$ distribution (Sec.~\ref{sec:dstar}),
giving more $\Dstar$ mesons per charm quark in the visible region than
\pythia.

Since the extrapolation factor is inversely proportional to the
visible cross section, fewer visible $\Dstar$ mesons in \powhegpythia\ 
lead to a larger extrapolation factor, with a ratio $\Ehad/\Eff$ of \upd{$1.054$} at the median.  The ratio is largest at low $y$, with
a maximum of \upd{$1.273$} at $0.02<y<0.05$ for \upd{$14<Q^2<23$}~GeV$^2$, and then it decreases with increasing $Q^2$ and finally becomes close to one above
$Q^2 = 100$~GeV$^2$. The origin of this shift at low $Q^2$ comes from the difference between fragmentation and
hadronization, with an additional contribution from the parton shower effects at  low $y$. 

To reach this conclusion, we checked whether the variations in our calculation
could account for the difference with \hvqdis. The matching uncertainty 
moves $\Ehad$ by at most \upd{$7.9$\%}. The charm-quark mass variation
changes $\Ehad/\Eff$ by $1.2$\% at the median, at most \upd{$4.2$\%}.
\upd{Only the matching with $h_d = 4m_c$ raises $\Ehad$ at low $y$, by at most $4$\%, against the $17$--$27$\% of $\Ehad/\Eff$}
\upd{in the lowest $y$ bins for $5.5 < Q^2 < 100$~GeV$^2$}, so they cannot explain the difference. Hadronization, in contrast, does produce such a pattern.
Adjusting it to the data, however, does not reduce the difference, as it can be seen by setting the 
Lund-Bowler function's $r_c$ parameter to \upd{$1.70$}, which is the value preferred by the
$z(\Dstar)$ distribution. This adjustment makes the $\Ehad/\Eff$ ratio even larger:
\upd{$1.084$} at the median, compared to \upd{$1.054$}. \upd{The $z(\Dstar)$ distribution is described as well with the Monash}
\upd{tune and $h_d = 4m_c$, which leaves the median of $\Ehad/\Eff$ unchanged ($1.055$).}

The difference in the extrapolation factors propagates to
the reduced charm cross section. The $\sigred$ obtained with \powhegpythia\ differs from the published one: the ratio is \upd{$1.062$} at the median and has a range of \upd{$0.80$--$1.41$}. 
The median of the ratio is $1.065$ below 
$Q^2 = 100$~GeV$^2$ and \upd{$1.010$} above. To make sure that this difference is not an artifact
of our procedure, we repeated the determination with \hvqdis\ and the
fragmentation function, using the same data and the same beauty
subtraction. The control agrees with the published values within
$2$\% at the median, with similar bin-by-bin deviations up to \upd{$32$\%}. This supports our procedure and shows that the
difference originates in the extrapolation factor itself.

Finally, we compare the size of this shift with the uncertainties.
While the experimental uncertainty is
$9.1$\% at the median, the theory uncertainties are \upd{$+2.8/{-}3.4$\%}
(\powhegpythia) and $8.1$\% (control). The shift between the
\powhegpythia\ redetermination and the control exceeds the
extrapolation uncertainties we recomputed using the parameters of
Ref.~\cite{H1:2018flt} in 8 of 39 bins. It also exceeds our own theory
uncertainties (scale, matching, and charm-quark mass variations), both
upward and downward, in 25 out of 39 bins. This is an effect beyond
NLO, from the parton shower and hadronization, that are precisely the sources
of the shift and that our variations do
not cover. A complete estimate of the uncertainty could be achieved by changing the internal parameters in \pythia\ or by using a different parton shower algorithm.

The framework applied here sets a new standard for describing heavy-quark production in DIS using modern calculations at NLO in QCD matched to parton showers and hadronization models.
It could be used in future analyses or reanalyses of HERA data to reassess acceptance corrections and extrapolations of visible cross sections. 
Such tools are also essential for fragmentation studies and for tuning Monte Carlo event generators to heavy-flavor data.
They may further support studies at the future Electron-Ion Collider, where reliable hadron-level predictions will be important for interpreting heavy-flavor measurements.

\subsection*{Acknowledgments}

We thank A.~Geiser for discussions.

We acknowledge support from the ERC Advanced Grant 101095857 {\it Conformal-EIC}.
C.D.P. is supported by the U.S. Department of Energy under Contract No. DESC0012704.
A.K. is supported by the University of Debrecen Program for Scientific Publication.
Project no.~2021-1.2.3-EU\_KP-2023-00214 has been implemented with the support
provided by the Ministry of Science and Technology of Hungary from the National
Research, Development and Innovation Fund, financed under the 2021-1.2.3-EU\_KP
funding scheme.
A.K. acknowledges the support of the National Research, Development and Innovation Office (NKFIH, Hungary) research grant 2026-4.1.1-MISSZI\'OK-2026-00005 and
the Digital Government Development and Project Management Ltd. for awarding us access to the Komondor HPC facility based in Hungary.

\appendix

\section{Redetermined reduced charm cross section}
\label{app:sigma-red}

Table~\ref{tab:sigma-red} lists the redetermined $\sigred$ with its uncertainties.

\begin{table}[h!]
  \begin{center}
    \small
    \begin{tabular}{cc|c|cc|cc|cc}
    \hline
    & & & \multicolumn{2}{c|}{\powhegpythia} & \multicolumn{2}{c|}{control, \hvqdis} & \multicolumn{2}{c}{Ref.~\cite{H1:2018flt}} \\
    $Q^2$ [GeV$^2$] & $x$ & exp. [\%] & $\sigred$ & th. [\%] & $\sigred$ & th. [\%] & $\sigred$ & tot. [\%] \\
    \hline
2.5 & 0.00035 & 13.2 & 0.0652 & $+5.3/{-}4.8$ & 0.0621 & 12.6 & 0.0544 & 12.0 \\
2.5 & 0.00018 & 11.7 & 0.1039 & $+5.2/{-}7.8$ & 0.0973 & 9.8 & 0.0917 & 12.9 \\
2.5 & 0.00013 & 12.4 & 0.1056 & $+7.5/{-}8.7$ & 0.0958 & 10.4 & 0.0911 & 12.3 \\
2.5 & 0.00007 & 21.0 & 0.1112 & $+10.6/{-}13.6$ & 0.1028 & 14.2 & 0.1105 & 12.1 \\
\hline
5 & 0.001 & 11.7 & 0.0870 & $+3.1/{-}2.4$ & 0.0798 & 13.6 & 0.0776 & 11.4 \\
5 & 0.00035 & 8.4 & 0.1255 & $+3.3/{-}5.4$ & 0.1141 & 8.1 & 0.1164 & 9.3 \\
5 & 0.00018 & 20.6 & 0.1353 & $+4.6/{-}6.1$ & 0.1273 & 8.2 & 0.1539 & 10.0 \\
5 & 0.00007 & 15.2 & 0.1594 & $+10.1/{-}12.9$ & 0.1507 & 13.4 & 0.1532 & 17.1 \\
\hline
7 & 0.0016 & 13.1 & 0.1028 & $+4.9/{-}5.6$ & 0.0865 & 18.7 & 0.0902 & 7.7 \\
7 & 0.0008 & 8.8 & 0.1315 & $+3.6/{-}5.1$ & 0.1183 & 11.4 & 0.1199 & 7.8 \\
7 & 0.0005 & 7.0 & 0.1714 & $+2.2/{-}4.4$ & 0.1604 & 8.4 & 0.1616 & 6.0 \\
7 & 0.0003 & 6.3 & 0.1986 & $+3.3/{-}7.4$ & 0.1846 & 7.0 & 0.1767 & 6.4 \\
7 & 0.00013 & 7.1 & 0.2388 & $+9.9/{-}12.3$ & 0.2288 & 11.0 & 0.2249 & 8.6 \\
\hline
12 & 0.003 & 14.6 & 0.1169 & $+3.5/{-}4.0$ & 0.0949 & 20.5 & 0.1010 & 7.8 \\
12 & 0.0015 & 7.7 & 0.1569 & $+1.9/{-}1.3$ & 0.1425 & 11.0 & 0.1476 & 6.2 \\
12 & 0.0008 & 5.4 & 0.1823 & $+2.5/{-}2.4$ & 0.1671 & 7.6 & 0.1813 & 5.1 \\
12 & 0.0005 & 5.6 & 0.2539 & $+2.0/{-}3.9$ & 0.2344 & 6.2 & 0.2410 & 5.3 \\
12 & 0.00022 & 7.0 & 0.3551 & $+4.9/{-}7.3$ & 0.3308 & 9.8 & 0.3161 & 8.0 \\
\hline
18 & 0.0045 & 13.0 & 0.1251 & $+2.8/{-}5.3$ & 0.1020 & 17.9 & 0.1137 & 8.7 \\
18 & 0.0025 & 7.7 & 0.1644 & $+2.4/{-}1.1$ & 0.1542 & 10.2 & 0.1630 & 4.7 \\
18 & 0.00135 & 5.9 & 0.2023 & $+2.6/{-}1.3$ & 0.1876 & 7.9 & 0.2016 & 4.7 \\
18 & 0.0008 & 6.1 & 0.2453 & $+3.3/{-}2.3$ & 0.2327 & 5.8 & 0.2554 & 4.9 \\
18 & 0.00035 & 7.8 & 0.3495 & $+4.4/{-}6.5$ & 0.3321 & 8.0 & 0.3198 & 8.1 \\
\hline
32 & 0.008 & 16.9 & 0.1269 & $+3.3/{-}4.5$ & 0.1086 & 15.9 & 0.0940 & 11.9 \\
32 & 0.0055 & 7.0 & 0.1450 & $+1.7/{-}2.4$ & 0.1393 & 8.3 & 0.1553 & 6.6 \\
32 & 0.0024 & 5.4 & 0.2333 & $+1.0/{-}1.0$ & 0.2236 & 6.5 & 0.2190 & 4.7 \\
32 & 0.0014 & 5.4 & 0.2873 & $+2.1/{-}1.7$ & 0.2721 & 5.7 & 0.2807 & 4.1 \\
32 & 0.0008 & 6.6 & 0.4165 & $+3.6/{-}4.7$ & 0.3995 & 5.4 & 0.3756 & 5.2 \\
\hline
60 & 0.015 & 35.4 & 0.0731 & $+2.2/{-}4.8$ & 0.0644 & 13.8 & 0.0946 & 11.5 \\
60 & 0.008 & 12.0 & 0.1603 & $+1.9/{-}2.2$ & 0.1560 & 5.4 & 0.1596 & 6.7 \\
60 & 0.005 & 9.1 & 0.1652 & $+1.5/{-}1.1$ & 0.1612 & 6.3 & 0.1925 & 5.0 \\
60 & 0.0032 & 6.5 & 0.2833 & $+2.0/{-}2.0$ & 0.2758 & 5.7 & 0.2576 & 4.4 \\
60 & 0.0014 & 8.3 & 0.3649 & $+1.4/{-}2.9$ & 0.3552 & 3.6 & 0.3254 & 5.9 \\
\hline
120 & 0.01 & 9.6 & 0.1485 & $+1.6/{-}1.5$ & 0.1472 & 4.4 & 0.1519 & 6.9 \\
120 & 0.002 & 12.5 & 0.3340 & $+4.3/{-}1.3$ & 0.3250 & 5.1 & 0.3766 & 6.5 \\
\hline
200 & 0.013 & 11.5 & 0.1944 & $+1.1/{-}1.0$ & 0.1934 & 5.5 & 0.1704 & 6.5 \\
200 & 0.005 & 13.3 & 0.2753 & $+1.6/{-}1.9$ & 0.2747 & 2.9 & 0.2389 & 6.0 \\
\hline
350 & 0.025 & 16.1 & 0.1087 & $+1.9/{-}1.7$ & 0.1097 & 4.1 & 0.1065 & 10.0 \\
350 & 0.01 & 14.7 & 0.2025 & $+1.2/{-}2.6$ & 0.2071 & 4.1 & 0.2230 & 8.7 \\
\hline

  \end{tabular}
  \caption{\small
    \label{tab:sigma-red}
    Redetermined $\sigred$ at the points of Ref.~\cite{H1:2018flt} assigned to the bins (Sec.~\ref{sec:Efactor}).
    tot.: total uncertainty of the published value.
    exp.: $\Dstar$ data and $f(b \to D^{*\pm})$ of the beauty subtraction, common to both determinations.
    th.: scale, matching, and $m_c$ (\powhegpythia), extrapolation uncertainty
    recomputed with the variations of Ref.~\cite{H1:2018flt} (control, symmetric,
    Sec.~\ref{sec:extrapolation}), each with the statistical uncertainty of $E$. The $2.45$\% of $f(c \to D^{*+})$ is not included.
  }
  \end{center}
\end{table}

\clearpage

\section{Numerical results}
\subsection{Extrapolation factors}
\begin{table}[h!]
  \begin{center}
    \begin{tabular}{lc}
    \hline
    \multicolumn{2}{l}{$\Ehad/\Eff$} \\
    \hline
    all 39 bins: median (range)                                   & \upd{$1.054$ ($0.981$--$1.273$)} \\
    lowest $y$ bin ($0.02<y<0.05$), $5.5<Q^2<100$~GeV$^2$          & \upd{$1.17$--$1.27$} \\
    \quad maximum, at \upd{$14<Q^2<23$}~GeV$^2$                          & \upd{$1.273$} \\
        higher $y$ bins, $Q^2<45$~GeV$^2$                              & \upd{$0.99$--$1.13$} \\
    higher $y$ bins, $45<Q^2<100$~GeV$^2$                          & \upd{$1.01$--$1.04$} \\
    $100<Q^2<158$~GeV$^2$                                         & \upd{$1.02$--$1.04$} \\
    $158<Q^2<251$~GeV$^2$                                         & \upd{$0.99$--$1.01$} \\
    $251<Q^2<1000$~GeV$^2$                                        & \upd{$0.98$--$1.00$} \\
    statistical uncertainty                                       & \upd{$0.6$--$2.8$\%} \\
    \hline
    \multicolumn{2}{l}{uncertainties (median half-width)} \\
    \hline
    seven-point scale envelope of the ratio                           & \upd{$5.7$\%} \\
    scale $\oplus$ matching $\oplus$ $m_c$                        & \upd{$5.8$\%} \\
    extrapolation uncertainty, variations of Ref.~\cite{H1:2018flt} (gray band) & $8.5$\% ($3.7$--$20.6$\%) \\
    shift $|\Ehad/\Eff-1|$                                        & \upd{$5.4$\%} \\
    bins outside the gray band                                    & $8$ of $39$ (\upd{$2$} within stat.\ unc.\ of the edge) \\
    \hline 
    \multicolumn{2}{l}{scale-envelope half-width \upd{of} $\Ehad$ and $\Eff$} \\ 
    \hline
    all 39 bins, median                                           & \upd{$1.5$\%} and $4.6$\% \\
    lowest $y$ bin, $Q^2>3.5$~GeV$^2$                             & \upd{$0.5$--$2.0$\%} and $2.1$--$12.1$\% \\
     highest $y$ bin, $Q^2<9$~GeV$^2$                              & \upd{$6.7$--$10.7$\%} and $10.3$--$13.3$\% \\
    \hline
  \end{tabular}
  \caption{\small
    \label{tab:Eratio}
    Ratio of the extrapolation factors of \powhegpythia\ and \hvqdis\ in the bins of the
    double-differential measurement (Fig.~\ref{fig:E-ratio}), and the
    scale-envelope half-widths of the two extrapolation factors separately.
  }
  \end{center}
\end{table}

\begin{table}[h!]
  \begin{center}
    \begin{tabular}{lccll}
    \hline
    factor & median & range & pattern & example bin \\
    \hline
    $\sigred$ at NLO            & $0.999$ & $0.990$--$1.017$ & compatible with one (stat.\ $0.2$--$1.0$\%) & \upd{$0.997$} \\
    azimuthal average           & $1.003$ & $0.998$--$1.020$ & $1.01$--$1.02$ at lowest $y$, $9<Q^2<100$                 & \upd{$1.014$} \\
    hardest emission            & \upd{$0.990$} & \upd{$0.953$--$1.038$} & \upd{$0.95$--$1.00$} in the lowest $y$ bin, $Q^2<100$;      & \upd{$0.990$} \\
                                &         &                  & below one for $y<0.16$, above one for $y>0.32$        &         \\
                                &         &                  & (\upd{$1.01$--$1.04$} for $Q^2<45$)                         &         \\
    parton shower               & \upd{$1.029$} & \upd{$0.945$--$1.118$} & \upd{$1.10$--$1.12$} at lowest $y$, $5.5<Q^2<100$;          & \upd{$1.111$} \\
                                &         &                  & $0.95$--$0.97$ at high $y$, $Q^2<23$                  &         \\
    FF vs.\ hadronization       & \upd{$1.046$} & \upd{$0.973$--$1.168$} & \upd{$1.10$--$1.17$} at lowest $y$, $5.5<Q^2<45$;           & \upd{$1.145$} \\
                                &         &                  & other $y$: \upd{$1.00$--$1.14$} ($Q^2<14$),                 &         \\
                                &         &                  & \upd{$1.01$--$1.05$} ($14<Q^2<45$), \upd{$0.97$--$1.01$} ($>45$)  &         \\
    hardest emission $\times$ shower & --- & \upd{$0.98$--$1.10$} & above $1.04$ only in the lowest $y$ bin               & \upd{$1.100$} \\
    \hline
  \end{tabular}
  \caption{\small
    \label{tab:Eratio-factors}
    Factors of the decomposition of $\Ehad/\Eff$ in Fig.~\ref{fig:E-ratio-factors} over the 39 bins.
    Apart from $\sigred$, a factor above one means fewer visible charm quarks or $\Dstar$ mesons in
    \powhegpythia\ than in \hvqdis. $Q^2$ in GeV$^2$. ``Lowest $y$'' is the lowest $y$ bin of each
    $Q^2$ interval: $0.02<y<0.05$ for $9<Q^2<14$~GeV$^2$, and $0.02<y<0.09$ for $Q^2<5.5$~GeV$^2$. Example bin: \upd{$14<Q^2<23$}~GeV$^2$, $0.02<y<0.05$, where the ratio is largest.
  }
  \end{center}
\end{table}

\clearpage

\subsection{Model dependence}
\begin{table}[h!]
  \begin{center}
    \begin{tabular}{lc}
    \hline
    \multicolumn{2}{l}{matching, $\Ehad(h_d)/\Ehad(2m_c)$} \\
    \hline
    $h_d = 4m_c$: range                                              & \upd{$0.944$--$1.041$} \\
    \quad \upd{highest $y$ bin}                                        & \upd{$-5.6$\% ($1.5<Q^2<3.5$), $-4.3$\% ($5.5<Q^2<9$)} \\
    \quad \upd{lowest $y$ bin}                                         & \upd{$+4.1$\% ($23<Q^2<45$), $+3.6$\% ($9<Q^2<14$)} \\
    \quad median statistical uncertainty                             & $0.66$\% \\
    $h_d = m_c$: range                                               & \upd{$0.947$--$1.079$} \\
    \quad highest $y$ bin                                            & \upd{$+7.9$\% ($3.5<Q^2<5.5$), $+6.0$\% ($1.5<Q^2<3.5$)} \\
    \quad lowest $y$ bin, \upd{$5.5<Q^2<100$}                               & \upd{$-3$ to $-5$\%} \\
    \quad median statistical uncertainty                             & \upd{$0.77$\%} \\
    larger of the two shifts per bin                                 & median \upd{$1.5$\%}, at most \upd{$7.9$\%} \\
    $Q^2>100$                                                        & \upd{within $1.3$\% of one} \\
    \hline
    \multicolumn{2}{l}{charm-quark mass, $m_c = 1.35$ and $1.65$~GeV} \\
    \hline
    $\sigred$ and $\sigvis^{\rm HAD}$ (same direction)               & $4$--$23$\% \\
    $\Ehad$                                                          & median $1$--$2$\%, at most \upd{$9.5$\%} (low $Q^2$, high $y$) \\
    $\Ehad/\Eff$, larger shift per bin               & median $1.2$\%, at most \upd{$4.2$\%} \\
    \hline
  \end{tabular}
  \caption{\small
    \label{tab:var-matching-mass}
    Effect of the matching and charm-quark mass variations on the hadron-level extrapolation
    factor in the 39 bins (\upd{Figs.~\ref{fig:E-ratio} and \ref{fig:E-ratio-variations}}). $Q^2$ in
    GeV$^2$. ``Lowest $y$'' is the lowest $y$ bin of each
    $Q^2$ interval: $0.02<y<0.05$ for $9<Q^2<14$~GeV$^2$, and $0.02<y<0.09$ for $Q^2<5.5$~GeV$^2$.  The mass variation is not shown separately in the figures.
  }
  \end{center}
\end{table}

\begin{table}[h!]
  \begin{center}
    \begin{tabular}{lcccc}
    \hline
     & Monash & \multicolumn{2}{c}{Lund-Bowler} & Peterson \\
     & $r_c = 1.32$ & $r_c = 1.00$ & \upd{$r_c = 1.70$} & $\epsilon_c = 0.05$ \\
    \hline
    mean $z(\Dstar)$ (data: $0.406$)               & \upd{$0.422$} & \upd{$0.430$} & \upd{$0.412$} & \upd{$0.423$} \\
    $\chi^2$ of the $z(\Dstar)$ shape (6 d.o.f.)   & \upd{$7.0$}  &       & \upd{$1.9$}   &  \\
    change of $\sigvis^{\rm HAD}$                  & ---     & $+2.2$\% & \upd{$-3.1$\%} & \upd{$-1.2$\%} \\
    \hline
    \multicolumn{5}{l}{$\Ehad({\rm var})/\Ehad({\rm Monash})$} \\
    \hline
    median                                         & ---     & $0.981$ & \upd{$1.027$} & $1.015$ \\
    range                                          & ---     & \upd{$0.885$--$1.025$} & \upd{$0.986$--$1.146$} & \upd{$0.952$--$1.046$} \\
    lowest $y$ bin                                 & ---     & \upd{$0.91$--$0.96$} & \upd{$1.057$--$1.146$} & no clear \\
                                                   &         & ($5.5<Q^2<23$) & ($Q^2<100$) & $y$ pattern \\
                            & $1.063$ & $1.038$ & $1.108$ & $1.085$ \\
    $Q^2>100$~GeV$^2$                              & ---     & \multicolumn{3}{c}{within \upd{$2.5$\%} of one} \\
    \hline
    median $\Ehad/\Eff$                            & \upd{$1.054$} & \upd{$1.030$} & \upd{$1.084$} & \upd{$1.070$} \\
    \hline
  \end{tabular}
  \caption{\small
    \label{tab:var-hadronization}
    Effect of the charm fragmentation in \pythia\ on the $\Dstar$ distributions in the visible phase
    space and on the hadron-level extrapolation factor in the 39 bins
    (Figs.~\ref{fig:E-ratio-variations} and \ref{fig:rc-scan}). The number of $\Dstar$ mesons per
    charm quark is \upd{$0.2005$--$0.2014$} for all settings. A parabola through the $\chi^2$ of the seven
    scanned values of $r_c$ has its minimum at \upd{$r_c = 1.64$}, with \upd{$1.50$--$1.78$} at
    $\chi^2_{\min}+1$. ``Lowest $y$'' as in Table~\ref{tab:var-matching-mass}.
    }
  \end{center}
\end{table}

\clearpage
\bibliographystyle{JHEP}
\bibliography{references}

@article{H1:2015dma,
    author = "Abramowicz, H. and others",
    collaboration = "H1, ZEUS",
    title = "{Combination of differential D$^{*\pm}$ cross-section measurements in deep-inelastic ep scattering at HERA}",
    eprint = "1503.06042",
    archivePrefix = "arXiv",
    primaryClass = "hep-ex",
    reportNumber = "DESY-15-037",
    doi = "10.1007/JHEP09(2015)149",
    journal = "JHEP",
    volume = "09",
    pages = "149",
    year = "2015"
}

@article{H1:2018flt,
    author = "Abramowicz, H. and others",
    collaboration = "H1, ZEUS",
    title = "{Combination and QCD analysis of charm and beauty production cross-section measurements in deep inelastic $ep$ scattering at HERA}",
    eprint = "1804.01019",
    archivePrefix = "arXiv",
    primaryClass = "hep-ex",
    reportNumber = "DESY 18-037, DESY-18-037",
    doi = "10.1140/epjc/s10052-018-5848-3",
    journal = "Eur. Phys. J. C",
    volume = "78",
    number = "6",
    pages = "473",
    year = "2018"
}

@article{Castro:2026xyr,
    author = "Castro, Santiago and Del Pio, Clara and Kardos, Adam and Moch, Sven-Olaf and Spourdalakis, Aris",
    title = "{Heavy-quark pair-production in DIS at NLO QCD matched to a parton shower}",
    eprint = "2606.21510",
    archivePrefix = "arXiv",
    primaryClass = "hep-ph",
    month = "6",
    year = "2026"
}

@article{H1:2011unn,
    author = "Aaron, F. D. and others",
    collaboration = "H1",
    title = "{Measurement of $D^{*\pm}$ Meson Production and Determination of $F_2^{c\bar c}$ at low $Q^2$ in Deep-Inelastic Scattering at HERA}",
    eprint = "1106.1028",
    archivePrefix = "arXiv",
    primaryClass = "hep-ex",
    reportNumber = "DESY-11-066",
    doi = "10.1140/epjc/s10052-011-1769-0",
    journal = "Eur. Phys. J. C",
    volume = "71",
    pages = "1769",
    year = "2011",
    note = "[Erratum: Eur.Phys.J.C 72, 2252 (2012)]"
}

@article{ZEUS:2013sym,
    author = "Abramowicz, H. and others",
    collaboration = "ZEUS",
    title = "{Measurement of $ D^{*\pm}$ production in deep inelastic scattering at HERA}",
    eprint = "1303.6578",
    archivePrefix = "arXiv",
    primaryClass = "hep-ex",
    reportNumber = "DESY-13-054",
    doi = "10.1007/JHEP05(2013)097",
    journal = "JHEP",
    volume = "05",
    pages = "097",
    year = "2013",
    note = "[Erratum: JHEP 02, 106 (2014)]"
}

@article{H1:2012xnw,
    author = "Abramowicz, H. and others",
    collaboration = "H1, ZEUS",
    title = "{Combination and QCD Analysis of Charm Production Cross Section Measurements in Deep-Inelastic ep Scattering at HERA}",
    eprint = "1211.1182",
    archivePrefix = "arXiv",
    primaryClass = "hep-ex",
    reportNumber = "DESY-12-172",
    doi = "10.1140/epjc/s10052-013-2311-3",
    journal = "Eur. Phys. J. C",
    volume = "73",
    number = "2",
    pages = "2311",
    year = "2013"
}

@article{Harris:1995tu,
    author = "Harris, B. W. and Smith, J.",
    title = "{Heavy quark correlations in deep inelastic electroproduction}",
    eprint = "hep-ph/9503484",
    archivePrefix = "arXiv",
    reportNumber = "ITP-SB-95-08",
    doi = "10.1016/0550-3213(95)00256-R",
    journal = "Nucl. Phys. B",
    volume = "452",
    pages = "109--160",
    year = "1995"
}

@article{Riemersma:1994hv,
    author = "Riemersma, S. and Smith, J. and van Neerven, W. L.",
    title = "{Rates for inclusive deep inelastic electroproduction of charm quarks at HERA}",
    eprint = "hep-ph/9411431",
    archivePrefix = "arXiv",
    reportNumber = "SMU-HEP-94-25, ITP-SB-94-59, INLO-PUB-16-94",
    doi = "10.1016/0370-2693(95)00036-K",
    journal = "Phys. Lett. B",
    volume = "347",
    pages = "143--151",
    year = "1995"
}

@article{Laenen:1992zk,
    author = "Laenen, Eric and Riemersma, S. and Smith, J. and van Neerven, W. L.",
    title = "{Complete $O(\alpha_s)$ corrections to heavy flavor structure functions in electroproduction}",
    reportNumber = "ITP-SB-92-09",
    doi = "10.1016/0550-3213(93)90201-Y",
    journal = "Nucl. Phys. B",
    volume = "392",
    pages = "162--228",
    year = "1993"
}

@article{Laenen:1992xs,
    author = "Laenen, Eric and Riemersma, S. and Smith, J. and van Neerven, W. L.",
    title = "{$O(\alpha_s)$ corrections to heavy flavor inclusive distributions in electroproduction}",
    reportNumber = "FERMILAB-PUB-92-271-T, ITP-SB-92-41",
    doi = "10.1016/0550-3213(93)90202-Z",
    journal = "Nucl. Phys. B",
    volume = "392",
    pages = "229--250",
    year = "1993"
}

@article{Nason:2004rx,
    author = "Nason, Paolo",
    title = "{A New method for combining NLO QCD with shower Monte Carlo algorithms}",
    eprint = "hep-ph/0409146",
    archivePrefix = "arXiv",
    reportNumber = "BICOCCA-FT-04-11",
    doi = "10.1088/1126-6708/2004/11/040",
    journal = "JHEP",
    volume = "11",
    pages = "040",
    year = "2004"
}

@article{Frixione:2007vw,
    author = "Frixione, Stefano and Nason, Paolo and Oleari, Carlo",
    title = "{Matching NLO QCD computations with Parton Shower simulations: the POWHEG method}",
    eprint = "0709.2092",
    archivePrefix = "arXiv",
    primaryClass = "hep-ph",
    reportNumber = "BICOCCA-FT-07-9, GEF-TH-21-2007",
    doi = "10.1088/1126-6708/2007/11/070",
    journal = "JHEP",
    volume = "11",
    pages = "070",
    year = "2007"
}

@article{Alioli:2010xd,
    author = "Alioli, Simone and Nason, Paolo and Oleari, Carlo and Re, Emanuele",
    title = "{A general framework for implementing NLO calculations in shower Monte Carlo programs: the POWHEG BOX}",
    eprint = "1002.2581",
    archivePrefix = "arXiv",
    primaryClass = "hep-ph",
    reportNumber = "DESY-10-018, SFB-CPP-10-22, IPPP-10-11, DCPT-10-22",
    doi = "10.1007/JHEP06(2010)043",
    journal = "JHEP",
    volume = "06",
    pages = "043",
    year = "2010"
}

@article{Frixione:2007nw,
    author = "Frixione, Stefano and Nason, Paolo and Ridolfi, Giovanni",
    title = "{A Positive-weight next-to-leading-order Monte Carlo for heavy flavour hadroproduction}",
    eprint = "0707.3088",
    archivePrefix = "arXiv",
    primaryClass = "hep-ph",
    reportNumber = "BICOCCA-FT-07-12, GEF-TH-19-2007",
    doi = "10.1088/1126-6708/2007/09/126",
    journal = "JHEP",
    volume = "09",
    pages = "126",
    year = "2007"
}

@article{Bierlich:2022pfr,
    author = "Bierlich, Christian and others",
    title = "{A comprehensive guide to the physics and usage of PYTHIA 8.3}",
    eprint = "2203.11601",
    archivePrefix = "arXiv",
    primaryClass = "hep-ph",
    reportNumber = "LU-TP 22-16, MCNET-22-04, FERMILAB-PUB-22-227-SCD",
    doi = "10.21468/SciPostPhysCodeb.8",
    journal = "SciPost Phys. Codeb.",
    volume = "2022",
    pages = "8",
    year = "2022"
}

@article{Skands:2014pea,
    author = "Skands, Peter and Carrazza, Stefano and Rojo, Juan",
    title = "{Tuning PYTHIA 8.1: the Monash 2013 Tune}",
    eprint = "1404.5630",
    archivePrefix = "arXiv",
    primaryClass = "hep-ph",
    reportNumber = "CERN-PH-TH-2014-069, MCNET-14-08, OUTP-14-05P",
    doi = "10.1140/epjc/s10052-014-3024-y",
    journal = "Eur. Phys. J. C",
    volume = "74",
    number = "8",
    pages = "3024",
    year = "2014"
}

@article{Alekhin:2017kpj,
    author = {Alekhin, S. and Bl{\"u}mlein, J. and Moch, S. and Placakyte, R.},
    title = "{Parton distribution functions, $\alpha_s$, and heavy-quark masses for LHC Run II}",
    eprint = "1701.05838",
    archivePrefix = "arXiv",
    primaryClass = "hep-ph",
    reportNumber = "DESY-16-179, DO-TH-16-13",
    doi = "10.1103/PhysRevD.96.014011",
    journal = "Phys. Rev. D",
    volume = "96",
    number = "1",
    pages = "014011",
    year = "2017"
}

@article{Buckley:2014ana,
    author = {Buckley, Andy and Ferrando, James and Lloyd, Stephen and Nordstr{\"o}m, Karl and Page, Ben and R{\"u}fenacht, Martin and Sch{\"o}nherr, Marek and Watt, Graeme},
    title = "{LHAPDF6: parton density access in the LHC precision era}",
    eprint = "1412.7420",
    archivePrefix = "arXiv",
    primaryClass = "hep-ph",
    reportNumber = "GLAS-PPE-2014-05, MCNET-14-29, IPPP-14-111, DCPT-14-222",
    doi = "10.1140/epjc/s10052-015-3318-8",
    journal = "Eur. Phys. J. C",
    volume = "75",
    pages = "132",
    year = "2015"
}

@article{Kartvelishvili:1977pi,
    author = "Kartvelishvili, V. G. and Likhoded, A. K. and Petrov, V. A.",
    title = "{On the Fragmentation Functions of Heavy Quarks Into Hadrons}",
    reportNumber = "IFVE-77-128",
    doi = "10.1016/0370-2693(78)90653-6",
    journal = "Phys. Lett. B",
    volume = "78",
    pages = "615--617",
    year = "1978"
}

@article{Peterson:1982ak,
    author = "Peterson, C. and Schlatter, D. and Schmitt, I. and Zerwas, Peter M.",
    title = "{Scaling Violations in Inclusive $e^+ e^-$ Annihilation Spectra}",
    reportNumber = "SLAC-PUB-2912",
    doi = "10.1103/PhysRevD.27.105",
    journal = "Phys. Rev. D",
    volume = "27",
    pages = "105",
    year = "1983"
}

@article{Bowler:1981sb,
    author = "Bowler, M. G.",
    title = "{$e^+ e^-$ Production of Heavy Quarks in the String Model}",
    reportNumber = "OXFORD-NP-31/81",
    doi = "10.1007/BF01574001",
    journal = "Z. Phys. C",
    volume = "11",
    pages = "169",
    year = "1981"
}

@article{Andersson:1983ia,
    author = "Andersson, Bo and Gustafson, G. and Ingelman, G. and Sj{\"o}strand, T.",
    title = "{Parton Fragmentation and String Dynamics}",
    reportNumber = "LU-TP-83-10",
    doi = "10.1016/0370-1573(83)90080-7",
    journal = "Phys. Rept.",
    volume = "97",
    pages = "31--145",
    year = "1983"
}

@article{H1:2008nbh,
    author = "Aaron, F. D. and others",
    collaboration = "H1",
    title = "{Study of Charm Fragmentation into $D^{*\pm}$ Mesons in Deep-Inelastic Scattering at HERA}",
    eprint = "0808.1003",
    archivePrefix = "arXiv",
    primaryClass = "hep-ex",
    reportNumber = "DESY-08-080",
    doi = "10.1140/epjc/s10052-008-0792-2",
    journal = "Eur. Phys. J. C",
    volume = "59",
    pages = "589--606",
    year = "2009"
}

@article{ZEUS:2008axw,
    author = "Chekanov, S. and others",
    collaboration = "ZEUS",
    title = "{Measurement of the charm fragmentation function in $D^*$ photoproduction at HERA}",
    eprint = "0901.1210",
    archivePrefix = "arXiv",
    primaryClass = "hep-ex",
    reportNumber = "DESY-08-209",
    doi = "10.1088/1126-6708/2009/04/082",
    journal = "JHEP",
    volume = "04",
    pages = "082",
    year = "2009"
}

@article{Frixione:1995ms,
    author = "Frixione, S. and Kunszt, Z. and Signer, A.",
    title = "{Three jet cross-sections to next-to-leading order}",
    eprint = "hep-ph/9512328",
    archivePrefix = "arXiv",
    reportNumber = "SLAC-PUB-7073, SLAC-PUB-95-7073, ETH-TH-95-42",
    doi = "10.1016/0550-3213(96)00110-1",
    journal = "Nucl. Phys. B",
    volume = "467",
    pages = "399--442",
    year = "1996"
}

@article{Buonocore:2024pdv,
    author = "Buonocore, Luca and Limatola, Giovanni and Nason, Paolo and Tramontano, Francesco",
    title = "{An event generator for Lepton-Hadron deep inelastic scattering at NLO+PS with POWHEG including mass effects}",
    eprint = "2406.05115",
    archivePrefix = "arXiv",
    primaryClass = "hep-ph",
    reportNumber = "CERN-TH-2024-070",
    doi = "10.1007/JHEP08(2024)083",
    journal = "JHEP",
    volume = "08",
    pages = "083",
    year = "2024"
}

@article{Banfi:2023mhz,
    author = {Banfi, Andrea and Ferrario Ravasio, Silvia and J{\"a}ger, Barbara and Karlberg, Alexander and Reichenbach, Felix and Zanderighi, Giulia},
    title = "{A POWHEG generator for deep inelastic scattering}",
    eprint = "2309.02127",
    archivePrefix = "arXiv",
    primaryClass = "hep-ph",
    reportNumber = "CERN-TH-2023-152",
    doi = "10.1007/JHEP02(2024)023",
    journal = "JHEP",
    volume = "02",
    pages = "023",
    year = "2024"
}

@article{Cabouat:2017rzi,
    author = {Cabouat, Baptiste and Sj{\"o}strand, Torbj{\"o}rn},
    title = "{Some Dipole Shower Studies}",
    eprint = "1710.00391",
    archivePrefix = "arXiv",
    primaryClass = "hep-ph",
    reportNumber = "MCNET-17-14, LU-TP-17-28",
    doi = "10.1140/epjc/s10052-018-5645-z",
    journal = "Eur. Phys. J. C",
    volume = "78",
    number = "3",
    pages = "226",
    year = "2018"
}

@article{Alekhin:2018pai,
    author = {Alekhin, S. and Bl{\"u}mlein, J. and Moch, S.},
    title = "{NLO PDFs from the ABMP16 fit}",
    eprint = "1803.07537",
    archivePrefix = "arXiv",
    primaryClass = "hep-ph",
    reportNumber = "DESY 18-026, DO-TH 17/28, DESY-18-026, DO-TH-17-28",
    doi = "10.1140/epjc/s10052-018-5947-1",
    journal = "Eur. Phys. J. C",
    volume = "78",
    number = "6",
    pages = "477",
    year = "2018"
}

@article{Burkhardt:1989ky,
    author = "Burkhardt, H. and Jegerlehner, F. and Penso, G. and Verzegnassi, C.",
    title = "{Uncertainties in the Hadronic Contribution to the QED Vacuum Polarization}",
    doi = "10.1007/BF01506546",
    journal = "Z. Phys. C",
    volume = "43",
    pages = "497--501",
    year = "1989"
}

\end{document}